\documentclass[11pt,reqno]{amsart}
\usepackage{amssymb}

\usepackage{enumitem}
\usepackage{amsthm,amsfonts,amssymb,euscript,color,bbm}
\usepackage{comment}
\usepackage{mathtools}
\usepackage{stmaryrd}
\usepackage{mathrsfs}
\usepackage{pifont}
\usepackage{amsfonts,amsmath,amssymb,amsthm,amscd,cancel}
\usepackage{graphicx}
\usepackage[]{geometry}
\usepackage{verbatim}
\usepackage{mathrsfs}
\usepackage{fancyhdr}
\usepackage{footnpag,footmisc}
\usepackage[normalem]{ulem}
\usepackage{float}

\usepackage{cite}
\usepackage{hyperref}
\usepackage{engord}
\usepackage[displaymath]{lineno}
\usepackage[utf8]{inputenc}

\theoremstyle{definition}
\newtheorem{theorem}{Theorem}[section]
\newtheorem{lemma}{Lemma}[section]
\newtheorem{proposition}{Proposition}[section]

\newtheorem{remark}{Remark}[section]

\newtheorem*{globaldef}{Definition}

\allowdisplaybreaks[4]

\DeclareMathAlphabet{\mathsfsl}{OT1}{cmss}{m}{sl}
\numberwithin{equation}{section}

\newcommand{\D}{\mathrm{d}}
\newcommand{\E}{\mathrm{e}}

\newcommand{\R}{\mathbb{R}}

\newcommand{\tr}{\mathrm{tr}}

\def\tr{\mathrm{tr}}

\newcommand{\ii}{\mathrm i}
\newcommand{\g}{\mathbf g}
\newcommand{\T}{\mathbf T}
\newcommand{\F}{\mathbf F}
\newcommand{\Ric}{\operatorname{Ric}}
\newcommand{\vol}{\operatorname{vol}}
\begin{document}
\title[]{Nonexistence of smooth stationary vacuum multi-black-hole configurations}

\author{Yishen Huang}
\address{Department of Mathematics, Sun Yat-sen University, Guangzhou, China}
\email{huangysh36@mail2.sysu.edu.cn}

\author{Jiongyue Li}
\address{Department of Mathematics, Sun Yat-sen University, Guangzhou, China}
\email{lijiongyue@mail.sysu.edu.cn}

\author{Junbin Li}
\address{Department of Mathematics, Sun Yat-sen University, Guangzhou, China}
\email{lijunbin@mail.sysu.edu.cn}

\author{Xi-Ping Zhu}
\address{Department of Mathematics, Sun Yat-sen University, Guangzhou, China}
\email{stszxp@mail.sysu.edu.cn}

\maketitle

\begin{abstract}
In this note, we remove the assumption of the bifurcate surface  connectedness  from the uniqueness
theorem of Huang--Li--Li--Zhu \cite{HLLZ} for smooth, asymptotically flat,
stationary vacuum black holes with non-degenerate horizons. 
With several black holes, there is a potential topological obstruction
to the exactness of the closed two-form arising in the Einstein--Maxwell
Harrison transformation.
We avoid this obstruction by using an electric Harrison transformation
of the Einstein--Maxwell--dilaton--axion system that preserves the
stationary connection one-form. Our rigidity argument uses the positive mass
theorem through Bray's mass-capacity inequality, with equality forced
by the transformed field equations.
\end{abstract}

\section{The main theorem}

In our previous paper~\cite{HLLZ}, we considered smooth, asymptotically flat,
stationary vacuum spacetimes in four dimensions describing the exterior of a single rotating
black hole whose horizon is non-degenerate. Under usual global
assumptions, we proved that the domain of outer
communications is isometric to the exterior of a subextremal Kerr black
hole, without assuming analyticity or any smallness condition.
Our proof combined the regular form of the Harrison transformation, first  introduced
by Radu~\cite{Radu2026b} for the black hole rigidity problem, with a null area
comparison based on the Raychaudhuri equation.
Together with the area-charge inequality, this yielded the hypotheses of the
Ionescu--Klainerman rigidity theorem~\cite{IonescuKlainerman2009}.
For a more detailed discussion of the black hole uniqueness problem and
earlier results, we refer the reader to~\cite{HLLZ}.

The purpose of this note is to remove the assumption that the bifurcate surface is
connected. We allow the bifurcate surface to consist of finitely many
disjoint two-spheres and prove that there can be only one. We also allow
for non-rotating horizon components.

In the global construction
of the Einstein--Maxwell Harrison transformation in \cite{HLLZ}, a closed two-form arising
in this construction must have zero integral over each bifurcate sphere.
With several components, Stokes' theorem gives only the vanishing of the sum
of these integrals. We avoid this difficulty by using a Harrison
transformation of the Einstein--Maxwell--dilaton--axion system which
preserves the stationary connection one-form.

It is also unclear how to use the null area comparison of~\cite{HLLZ}
to rule out multiple components of the bifurcate surface.
Motivated by the work of Bunting--Masood-ul-Alam~\cite{BuntingMasoodulAlam1987}
on static black hole uniqueness, we apply the positive mass theorem in the
form of Bray's mass-capacity inequality~\cite{Bray2001} to a conformally
rescaled slice with prescribed mean curvature of the limiting spacetime. The transformed field equations
yield the reverse inequality. Equality thus forces the rescaled slice to be
a spatial Schwarzschild exterior, whose boundary is a single sphere.
Hence there can be only one black hole.
The Harrison transformation is essential here, as this argument fails for
rotating Kerr itself and works only in the transformed limit, where the
rotation is encoded in the matter fields and the $t=0$ slice is conformal
to a spatial Schwarzschild exterior (see Section~\ref{sec:kerr-example}).

Under suitable assumptions on the ergoregion, Alexakis~\cite{Alexakis2026}
recently reduced the uniqueness problem for one or more rotating,
non-degenerate black holes to the axisymmetric case, and then the results of
Han--Khuri--Weinstein--Xiong~\cite{HKWX2026,HKWX2026EM} apply in the vacuum
and electrovacuum cases, respectively.
He also discusses extensions of his approach to more general matter fields
and nonzero cosmological constants.

We now state our assumptions, following~\cite{HLLZ} and using the
description of the slice and the bifurcate spheres in Wong--Yu~\cite{WongYu2014}.

\begingroup
\renewcommand{\theequation}{AF}
\begin{globaldef}
Let $(\mathbf M,\mathbf g)$ be a smooth  Lorentzian $4$-dimensional manifold 
with a smooth stationary Killing field $\mathbf T$ such that
$$
 \operatorname{Ric}(\mathbf g)=0,\quad
 \mathcal L_{\mathbf T}\mathbf g=0.
$$
We call $(\mathbf{M},\mathbf{g})$ a regular non-degenerate stationary vacuum spacetime if the following conditions are verified.
\begin{enumerate}[wide, font=\bfseries, leftmargin=*, labelsep=0.5em]
\item[(1)] (\emph{Asymptotic flatness.})
There is an open subset $\mathbf M^{(end)}\subset\mathbf M$
diffeomorphic to
$\mathbb R\times\{x\in\mathbb R^3:|x|>R_0\}$ for some sufficiently
large $R_0$. In the corresponding coordinates $(t,x^i)$, with
$r=|x|$, the metric satisfies
\begin{equation} \label{eq:af}
 \mathbf g_{00}=-1+\frac{2M}{r}+O_6(r^{-2}),\quad
 \mathbf g_{ij}=\delta_{ij}+O_6(r^{-1}),\quad
 \mathbf g_{0i}=O_6(r^{-2}).
\end{equation}
$u=O_m(r^{-b})$ means that $\partial_x^\alpha u=O(r^{-b-|\alpha|})$
for $|\alpha|\le m$. We assume $\mathbf T=\partial_t$, with $t=x^0$. We define the domain of outer communications by
$$
 \mathbf E=I^-(\mathbf M^{(end)})\cap I^+(\mathbf M^{(end)}).
$$

\item[(2)] (\emph{Completeness and topology.})
The region $\mathbf E$ is globally hyperbolic, and every orbit of
$\mathbf T$ in $\mathbf E$ is complete and intersects a given
spacelike hypersurface $\Sigma_0$, whose portion in $\mathbf E$ is
Cauchy. We assume that $\Sigma_0$ agrees with $t=0$ in
$\mathbf M^{(end)}$ and that there is a diffeomorphism
$$
 \Phi:\mathbb R^3\setminus\bigcup_{i=1}^p\overline{B_{\frac12}(b_i)}
 \to\Sigma_0,
$$
where $1\le p<\infty$ and the closed unit balls centered at
$b_1,\ldots,b_p$ are pairwise disjoint.

\item[(3)] (\emph{Smooth bifurcate spheres.})
Let
$$
 S=\partial I^-(\mathbf M^{(end)})\cap\partial I^+(\mathbf M^{(end)}).
$$
We assume that
$$
 \Sigma_0\cap\mathbf E
 =\Phi\left(\mathbb R^3\setminus\bigcup_{i=1}^p\overline{B_1(b_i)}\right),
 \quad S=\bigcup_{i=1}^p S_i,
 \quad S_i=\Phi(\partial B_1(b_i)).
$$
There is a neighborhood $\mathcal O$ of $S$ in $\mathbf M$ such that
$$
 \mathcal H^+=\mathcal O\cap\partial I^-(\mathbf M^{(end)}),\quad
 \mathcal H^-=\mathcal O\cap\partial I^+(\mathbf M^{(end)})
$$
are smooth embedded hypersurfaces diffeomorphic to $S\times(-1,1)$.
They are null and non-expanding, meaning that their null expansions
vanish, and they intersect transversely in $S$.

\item[(4)] (\emph{Tangency at the horizon.})
The stationary Killing field $\mathbf T$ is tangent to both
$\mathcal H^+$ and $\mathcal H^-$.
\end{enumerate}
\end{globaldef}
\endgroup

The main theorem is the following.
\begin{theorem}\label{thm:main}
Suppose that $(\mathbf M,\mathbf g)$ is a regular non-degenerate
stationary vacuum spacetime. Assume moreover that
$\Sigma_0\cap\mathbf E$ is maximal.
Then the bifurcate surface $S$ is connected. As a consequence, the domain of outer communications of $(\mathbf M,\mathbf g)$ is isometric to the exterior of Kerr with $0\le |J|<M^2$. 
\end{theorem}
\begin{remark}
This theorem allows the case that $\mathbf T$ vanishes on some or all connected components of the bifurcate surface.  Once the connectedness of $S$ is established, the rotating case follows from~\cite{HLLZ} and the non-rotating case from the staticity theorem of Sudarsky--Wald~\cite{SW93} and the uniqueness theorem of Bunting--Masood-ul-Alam~\cite{BuntingMasoodulAlam1987}. It is also possible to recover the Kerr metric (including Schwarzschild) directly by the rigidity provided by the positive mass theorem. See the discussion in the proof.
\end{remark}

\begin{remark}
The existence of the maximal slice follows from \cite{ChruscielWald}, which allows multiple black holes. 
\end{remark}

\subsection*{Note added}

We recently became aware of a preprint of Lin~\cite{Lin2026}
posted on Hexagon, in which a complete classification of smooth stationary
electrovacuum black holes in four dimensions, including the case of
multiple black holes, is asserted.
The argument in~\cite{Lin2026} builds on the approach of our previous paper~\cite{HLLZ}.
At the time, we were already writing up an independent proof of the classification
under our hypotheses. In view of the appearance of~\cite{Lin2026}, we have decided
to present first what we consider the central case, namely the non-degenerate
vacuum case with a possibly disconnected bifurcate surface. For a single black hole,
our results in the charged and degenerate cases have already been announced
in several talks and written up in preliminary manuscripts. We plan to
incorporate these results into a unified treatment based on the approach
developed in the present paper.

\subsection*{Acknowledgement}

The authors are supported by National Key R\&D Program of China (No. 2022YFA1005400, No. 2024YFA1015000) and NSFC (12671077, 12326602, 12141106).

\subsection*{AI Use Declaration}
Our initial idea was to use a Harrison transformation followed by a similar argument of Bunting--Masood-ul-Alam. We identified a potential topological obstruction to applying the Einstein–Maxwell Harrison transformation globally in the presence of multiple black holes and explored the possibility of coupling gravity to other matter fields. AI tools suggested the Einstein–Maxwell–dilaton–axion (EMDA) system and provided both the final choice of the one-form $X$ and the completion of squares used to prove the reverse mass-capacity inequality. We also used AI tools to help draft, edit, and polish the text.

\section{The Harrison transformation for the EMDA system}\label{sec:harrison}

In the following $\Sigma_0$ denotes the exterior portion of the hypersurface
together with its boundary $S$. Write $\T=N_0n_0+X_0$ on $\Sigma_0$,
where $n_0$ is the future unit normal and $X_0$ is tangent to $\Sigma_0$.
With $h_0$ and $K_0$ the induced metric and second fundamental form,
the lapse satisfies
$$
 \Delta_{h_0}N_0=|K_0|_{h_0}^2N_0,\quad
 N_0|_S=0,\quad N_0\to1.
$$
The maximum principle gives $0<N_0<1$ in the interior. Thus
$f=-\g(\T,\T)=N_0^2-|X_0|_{h_0}^2<1$. The flow of $\T$ identifies $\mathbf E$ with
$\R\times\Sigma_0^\circ$. In particular, $\mathbf E$ is simply connected.

Set $\T^\flat=\g(\T,\cdot)$ and write
$$
 F_{\alpha\beta}=\nabla_\alpha\T_\beta,\quad
 \mathcal F_{\alpha\beta}=F_{\alpha\beta}
 +\frac{\ii}{2}\epsilon_{\alpha\beta\mu\nu}F^{\mu\nu}.
$$
We denote the vacuum solution by $\g=\g_0$. Since $2\iota_\T\mathcal F$
is closed in vacuum and $\mathbf E$ is simply connected, the Ernst
potential $\sigma$ is globally defined. We normalize it by
\begin{equation}\label{eq:seed}
 \D\sigma=2\iota_{\T}\mathcal F,\quad
 \sigma=f+\ii\psi,\quad \sigma\to1
 \quad\text{at spatial infinity}.
\end{equation}
We shall construct a family of stationary solutions of the
Einstein--Maxwell--dilaton--axion (EMDA) equations starting from $\g$.
The main reason for introducing the dilaton and the axion is that
the electric Harrison transformation of Gal'tsov--Kechkin~\cite{GK94}
allows us to keep the stationary connection one-form fixed.

\subsection{The Harrison transformation of the Ernst potentials}
The EMDA fields consist of $(\g,\F,\phi,\kappa)$, where $\F$ is the Maxwell two-form,
$\phi$ is the dilaton and $\kappa$ is the axion, both of which are real functions. Set
$$
 ({}^{\star_{\g}}\F)^{\mu\nu}=\frac12\epsilon^{\mu\nu\rho\sigma}\F_{\rho\sigma},
 \quad z=\E^{-2\phi}+\ii\kappa,
$$
where $\epsilon$ is the volume tensor of $\g$.  With this convention the field equations are
\begin{equation}\label{eq:emda}
\begin{aligned}
 \Ric(\g)_{\mu\nu}
 &=2\partial_\mu\phi\,\partial_\nu\phi
 +\frac12 \E^{4\phi}\partial_\mu\kappa\,\partial_\nu\kappa
 +\E^{-2\phi}\left(\F_{\mu\alpha}\F_\nu{}^\alpha
             -\frac14\g_{\mu\nu}\F_{\alpha\beta}\F^{\alpha\beta}\right),\\
 \nabla_\mu({}^{\star_{\g}}\F)^{\mu\nu}&=0,\\
 \nabla_\mu(\E^{-2\phi}\F^{\mu\nu}+\kappa({}^{\star_{\g}}\F)^{\mu\nu})&=0,\\
 \Box_{\g}\phi
 &=\frac12\E^{4\phi}|\D\kappa|_{\g}^2
       -\frac14\E^{-2\phi}\F_{\alpha\beta}\F^{\alpha\beta},\\
 \nabla_\mu(\E^{4\phi}\nabla^\mu\kappa)
 &=\frac12\F_{\alpha\beta}({}^{\star_{\g}}\F)^{\alpha\beta}.
\end{aligned}
\end{equation}
Note that when $\phi=\kappa=0$ we have $\F_{\alpha\beta}\F^{\alpha\beta}=\F_{\alpha\beta}({}^{\star_{\g}}\F)^{\alpha\beta}=0$, so EMDA does not reduce to a general Einstein--Maxwell system.  In particular, the Reissner--Nordstr\"om black hole is not a solution of this system.

The Harrison transformation considered in this paper is a transformation between stationary
solutions of the EMDA equations. Suppose that the stationary metric
is written in the form
$$
 \g=-f(\D t+\theta)^2+f^{-1}\gamma,
$$
where $f=-\g(\T,\T)$, $\T$ is the stationary Killing field,
$t$ is chosen so that $\partial_t=\T$, $\theta$ is the stationary
connection one-form with
$$
 \D\theta=-f^{-2}\,{}^{\star_\gamma}
 \big(\iota_{\T}({}^{\star_{\g}}\D\T^\flat)\big),
$$
and $\gamma$ is the three-dimensional quotient metric.
We first work where $\T$ is not null. The Hodge star relative to
$\gamma$ is taken with respect to the orientation
$\vol_\gamma=f\iota_{\T}\vol_{\g}$.

Suppose that $\mathcal L_{\T}\F=0$ and
$\mathcal L_{\T}\phi=\mathcal L_{\T}\kappa=0$.
The gravitational Ernst potential $\mathcal E$ and the electromagnetic
potential $\Phi$ are defined by
$$
 \mathcal E=f+\ii\psi+v\Phi,\quad \Phi=\ii u-zv,
$$
with
\begin{equation}\label{eq:twist}
\begin{aligned}
 \D v&=-\iota_{\T}\F,\\
 \D u&=\iota_{\T}(\E^{-2\phi}{}^{\star_{\g}}\F-\kappa\F),\\
 \D\psi&=\iota_{\T}({}^{\star_{\g}}\D\T^\flat)+v\D u-u\D v.
\end{aligned}
\end{equation}
It follows that
$$
 \D\Phi+v\D z=\ii\,\D u-z\,\D v
 =\E^{-2\phi}\iota_{\T}(\F+\ii\,{}^{\star_{\g}}\F).
$$
The reconstruction formula is therefore
\begin{equation}\label{eq:reconstruction}
 \F+\ii\,{}^{\star_{\g}}\F=-\frac{\E^{2\phi}}{f}\left(
 \T^\flat\wedge(\D\Phi+v\D z)
 +\ii\,{}^{\star_{\g}}\big(\T^\flat\wedge(\D\Phi+v\D z)\big)\right).
\end{equation}

Following Gal'tsov--Kechkin~\cite{GK}, we introduce the matrix potential%
\footnote{We retain the normalization of $u,v$ in~\cite{GK94},
so $\F=\sqrt{2}\,\F_{\rm GK}$. In the notation of~\cite{GK}, we have
$\theta=-\omega$, $\gamma=h$, $\psi=-\chi$ and $Z=\ii\overline{Z_{\rm GK}}$.
In particular, $\Phi=\ii\overline{\Phi_{\rm GK}}$.}
$$
 Z=\begin{pmatrix}\mathcal E&\Phi\\ \Phi&-z\end{pmatrix},\quad
 X=\operatorname{Re}Z.
$$
For both timelike and spacelike $\T$, the EMDA equations are equivalent
to the following reduced equations (see Gal'tsov--Sharakin~\cite{GS97} with $p=1$)
\begin{equation}\label{eq:potentials}
\begin{aligned}
 \Delta_\gamma Z
 &=\gamma^{ij}(\partial_i Z)X^{-1}(\partial_j Z),\\
 \Ric(\gamma)_{ij}
 &=\frac12\operatorname{Re}\tr\big(
 X^{-1}(\partial_i Z)X^{-1}(\partial_j\overline Z)\big).
\end{aligned}
\end{equation}
These are the harmonic map equation for $Z$ and $\Ric(\gamma)=Z^*\mathfrak g$,
respectively. In our notation the target metric is
\begin{equation}\label{eq:target}
\begin{aligned}
 \mathfrak g&=\frac12\tr(X^{-1}\D Z\,X^{-1}\D\overline Z)\\
 &=\frac{(\D f)^2+(\D\psi-v\D u+u\D v)^2}{2f^2}
   -\frac{\E^{-2\phi}(\D v)^2+\E^{2\phi}(\D u-\kappa\D v)^2}{f}+2(\D\phi)^2+\frac12 \E^{4\phi}(\D\kappa)^2.
\end{aligned}
\end{equation}

For any constant $A\in\mathrm{GL}(2,\mathbb R)$ the congruence
$Z\mapsto A^{\mathsf t}ZA$ acts in the same way on $X$ and $\D Z$.
By cyclicity of the trace in \eqref{eq:target}, this is an isometry
and hence preserves \eqref{eq:potentials} with $\gamma$ unchanged.
For the electric Harrison transformation we take, as in~\cite{GK},
\begin{equation}\label{eq:harrison}
 Z_\lambda=A^{\mathsf t}ZA,\quad
 A=\begin{pmatrix}1&\lambda\\0&1\end{pmatrix},\quad 0\le\lambda\le1 .
\end{equation}
Applied to the vacuum potantial $Z_0=\operatorname{diag}(\sigma,-1)$ of
$\g_0=\g$, this gives
\begin{equation}\label{eq:electric-ernst}
 Z_\lambda=A^{\mathsf t}Z_0 A
 =\begin{pmatrix}\sigma&\lambda\sigma\\
 \lambda\sigma&-1+\lambda^2\sigma\end{pmatrix}.
\end{equation}
In particular,
\begin{equation}\label{eq:parameters}
 z_\lambda=1-\lambda^2\sigma,\quad
 s_\lambda=\operatorname{Re}z_\lambda=1-\lambda^2 f .
\end{equation}
We work where $s_\lambda>0$, which holds for the whole family if $f<1$.
Substituting $\Phi_\lambda=\lambda\sigma$ and
$\mathcal E_\lambda=\sigma$ in the definitions of the potentials gives
\begin{equation}\label{eq:electric}
\begin{aligned}
 &\text{Gravitational potentials}\quad &
 f_\lambda&=\frac f{s_\lambda},\quad &
 \psi_\lambda&=\frac{\psi}{s_\lambda},\\[0.4ex]
 &\text{Electromagnetic potentials}\quad &
 v_\lambda&=-\frac{\lambda f}{s_\lambda},\quad &
 u_\lambda&=\frac{\lambda\psi}{s_\lambda},\\[0.4ex]
 &\text{Dilaton and axion}\quad &
 \E^{-2\phi_\lambda}&=s_\lambda,\quad &
 \kappa_\lambda&=-\lambda^2\psi.
\end{aligned}
\end{equation}

We now recover the metric. The crucial cancellation in the twist equation is
$$
 \D\psi_\lambda-v_\lambda\D u_\lambda+u_\lambda\D v_\lambda
 =\frac{s_\lambda\D\psi+\lambda^2\psi\D f+\lambda^2(f\D\psi-\psi\D f)}{s_\lambda^2}
 =\frac{\D\psi}{s_\lambda^2}.
$$
As $f_\lambda^2=\frac{f^2}{s_\lambda^2}$, equation \eqref{eq:twist} gives
$\D\theta_\lambda=\D\theta$. Thus we may take $\theta_\lambda=\theta$,
 which gives
\begin{equation}\label{eq:split}
 \g_\lambda=-\frac f{s_\lambda}(\D t+\theta)^2+\frac{s_\lambda}{f}\gamma .
\end{equation}
\begin{remark}\label{rem:matrix-choice}
We choose $A$ in \eqref{eq:harrison} to preserve the connection one-form
$\theta$ and to reach the critical regime at $\lambda=1$.
Since $f\to1$ at infinity, $s_\lambda\to1-\lambda^2$, with
$s_1=1-f=\frac{2M}{r}+O(r^{-2})$ at the critical value.
With the normalization $A_{22}=1$, $\det A>0$ and $A_{12}=\lambda\ge0$, one can show that 
this choice is unique up to an electric gauge transformation.\end{remark}

\subsection{The regular formulas}
We now extend the Harrison transformation across $\{f=0\}$.
As in~\cite{HLLZ}, we cannot assume a priori that this set has empty
interior. We first rewrite \eqref{eq:split} on $\{f\ne0\}$ as
$$
 \frac{1}{s_\lambda}\g_\lambda
 =-f\left(\frac{\D t+\theta_\lambda}{s_\lambda}\right)^2+f^{-1}\gamma.
$$
Note here that in reconstructing $\mathbf g_\lambda$ we still use the original time function $t$. We will see below that this will not break the smoothness of $\mathbf g_\lambda$ across the bifurcate spheres, in contrast to \cite{HLLZ}. Comparing this with $\g=-f(\D t+\theta)^2+f^{-1}\gamma$, we introduce
the stationary one-form
\begin{equation}\label{eq:introductionWlambda}
 W_\lambda=(\D t+\theta_\lambda)-s_\lambda(\D t+\theta).
\end{equation}
Since $\T^\flat=-f(\D t+\theta)$, we obtain
\begin{equation}\label{eq:regular-metric}
 \g_\lambda=s_\lambda\g+\T^\flat\otimes W_\lambda
 +W_\lambda\otimes\T^\flat-\frac f{s_\lambda}W_\lambda\otimes W_\lambda.
\end{equation}
Here $W_\lambda$ plays the role of $\frac{W_q}{4}$ in~\cite{HLLZ}.
In the present case we have $\theta_\lambda=\theta$.
Thus \eqref{eq:introductionWlambda} gives directly
\begin{equation}\label{eq:wlambda-identities}
 W_\lambda=-\lambda^2\T^\flat,\quad
 \D W_\lambda=-2\lambda^2 F,\quad W_\lambda(\T)=\lambda^2f.
\end{equation}
In particular, $W_\lambda$ is globally defined and smooth across
$\{f=0\}$. At every zero of $\T$ on a bifurcate sphere we have
$s_\lambda=1$ and $W_\lambda=0$, independently of the value of $\psi$. Substituting $W_\lambda=-\lambda^2\T^\flat$ gives the explicit regular formulas
\begin{equation}\label{eq:fields}
\begin{aligned}
 \g_\lambda&=s_\lambda\g-\frac{\lambda^2(1+s_\lambda)}{s_\lambda}(\T^\flat)^2,\\
 \g_\lambda^{-1}&=s_\lambda^{-1}\big(\g^{-1}+\lambda^2(1+s_\lambda)\T\otimes\T\big).
\end{aligned}
\end{equation}
Equivalently, defining a linear map on each tangent space, we have
\begin{equation}\label{eq:harrison-metric}
 A_\lambda V=V+\frac{W_\lambda(V)}{s_\lambda}\T,\quad
 \g_\lambda=s_\lambda A_\lambda^*\g.
\end{equation}
It follows from \eqref{eq:wlambda-identities} that
\begin{equation}\label{eq:alambda-inverse}
 \det A_\lambda=\frac1{s_\lambda},\quad
 A_\lambda^{-1}V=V-W_\lambda(V)\T.
\end{equation}
Consequently, wherever $s_\lambda>0$, the metrics $\g_\lambda$ are
Lorentzian, with
$$
 \g_0=\g,\quad \mathcal L_{\T}\g_\lambda=0,\quad
 \g_\lambda(\T,\cdot)=\frac{\T^\flat}{s_\lambda},
 \quad \vol_{\g_\lambda}=s_\lambda\vol_{\g}.
$$

We now reconstruct the Maxwell field $\F_\lambda$ on $\{f\ne0\}$.
By \eqref{eq:electric-ernst} and \eqref{eq:electric},
$$
 \D\Phi_\lambda+v_\lambda\D z_\lambda
 =\lambda\left(1+\frac{\lambda^2 f}{s_\lambda}\right)\D\sigma
 =\frac{\lambda}{s_\lambda}\D\sigma .
$$
Since $\E^{2\phi_\lambda}=\frac1{s_\lambda}$,
$f_\lambda=\frac{f}{s_\lambda}$ and
$\g_\lambda(\T,\cdot)=\frac{\T^\flat}{s_\lambda}$, the reconstruction
formula \eqref{eq:reconstruction} gives
\begin{equation}\label{eq:maxwell-reconstruction}
 \F_\lambda+\ii\,{}^{\star_{\g_\lambda}}\F_\lambda
 =-\frac{\lambda}{f s_\lambda^2}\left(
 \T^\flat\wedge\D\sigma
 +\ii\,{}^{\star_{\g_\lambda}}(\T^\flat\wedge\D\sigma)\right).
\end{equation}
To eliminate the factor $\frac1f$, we apply the same decomposition to
the vacuum Killing form. Since $2\iota_{\T}\mathcal F=\D\sigma$, we have
$$
 2\mathcal F=-\frac1f\left(\T^\flat\wedge\D\sigma
 +\ii\,{}^{\star_{\g}}(\T^\flat\wedge\D\sigma)\right).
$$
We compare these two formulas. For any two-form $\Omega$, \eqref{eq:harrison-metric} gives
$$
 A_\lambda^*\Omega=\Omega+\frac1{s_\lambda}W_\lambda\wedge\iota_{\T}\Omega .
$$
Since $\T(\sigma)=0$ by \eqref{eq:seed} and $W_\lambda=-\lambda^2\T^\flat$,
we obtain
$$
 A_\lambda^*(\T^\flat\wedge\D\sigma)
 =\T^\flat\wedge\D\sigma-\frac{f}{s_\lambda}W_\lambda\wedge\D\sigma
 =\frac1{s_\lambda}\T^\flat\wedge\D\sigma.
$$
Since $A_\lambda$ preserves orientation by \eqref{eq:alambda-inverse},
naturality and conformal invariance of the Hodge star on two-forms
in four dimensions give
$$
 A_\lambda^*({}^{\star_{\g}}\Omega)
 ={}^{\star_{A_\lambda^*\g}}(A_\lambda^*\Omega)
 ={}^{\star_{\g_\lambda}}(A_\lambda^*\Omega).
$$
Pulling back the expression for $2\mathcal F$ by $A_\lambda$ thus gives
$$
\begin{aligned}
 2A_\lambda^*\mathcal F
 &=-\frac1f\left(A_\lambda^*(\T^\flat\wedge\D\sigma)
 +\ii\,{}^{\star_{\g_\lambda}}\big(A_\lambda^*(\T^\flat\wedge\D\sigma)\big)\right)\\
 &=-\frac1{f s_\lambda}\left(\T^\flat\wedge\D\sigma
 +\ii\,{}^{\star_{\g_\lambda}}(\T^\flat\wedge\D\sigma)\right).
\end{aligned}
$$
Multiplying by $\frac{\lambda}{s_\lambda}$ and comparing with
\eqref{eq:maxwell-reconstruction}, we obtain
\begin{equation}\label{eq:transformed-two-form}
 \F_\lambda+\ii\,{}^{\star_{\g_\lambda}}\F_\lambda
 =\frac{2\lambda}{s_\lambda}A_\lambda^*\mathcal F .
\end{equation}
Taking real parts and using $2F=\D\T^\flat$, we obtain
\begin{equation}\label{eq:maxwell-pullback}
 \F_\lambda=\frac{\lambda}{s_\lambda}A_\lambda^*(\D\T^\flat).
\end{equation}
We use \eqref{eq:maxwell-pullback} to define $\F_\lambda$ wherever
$s_\lambda>0$. The Hodge star identity above then gives
\eqref{eq:transformed-two-form} throughout this region.

For later use, we express $\F_\lambda$ directly in terms of the
transformed metric. Since $\iota_{\T}\D\T^\flat=\D f$ and
$\D s_\lambda=-\lambda^2\D f$, the pullback formula gives
$$
 A_\lambda^*(\D\T^\flat)
 =\D\T^\flat-\frac{\lambda^2}{s_\lambda}\T^\flat\wedge\D f
 =s_\lambda\,\D\left(\frac{\T^\flat}{s_\lambda}\right).
$$
Substituting into \eqref{eq:maxwell-pullback} and using
$\g_\lambda(\T,\cdot)=\frac{\T^\flat}{s_\lambda}$, we obtain
\begin{equation}\label{eq:regular-maxwell}
 \F_\lambda=\lambda\,\D\big(\g_\lambda(\T,\cdot)\big).
\end{equation}

\begin{proposition}\label{regular}
The fields $(\g_\lambda,\F_\lambda,\phi_\lambda,\kappa_\lambda)$ defined by
\eqref{eq:fields}, \eqref{eq:maxwell-pullback} and \eqref{eq:electric}
are jointly smooth in spacetime and $\lambda$ wherever $s_\lambda>0$
and satisfy the EMDA equations \eqref{eq:emda} there, including at zeros of $f$.
At $\lambda=0$ they reduce to $(\g,0,0,0)$. In particular,
\begin{equation}\label{eq:ric}
\begin{aligned}
 \Ric(\g_\lambda)_{\mu\nu}
 &=2\partial_\mu\phi_\lambda\,\partial_\nu\phi_\lambda
 +\frac12\E^{4\phi_\lambda}
   \partial_\mu\kappa_\lambda\,\partial_\nu\kappa_\lambda\\
 &\quad+\E^{-2\phi_\lambda}\left(
 (\F_\lambda)_{\mu\alpha}(\F_\lambda)_\nu{}^\alpha
 -\frac14(\g_\lambda)_{\mu\nu}
 (\F_\lambda)_{\alpha\beta}(\F_\lambda)^{\alpha\beta}\right),
\end{aligned}
\end{equation}
where indices are raised using $\g_\lambda$.
\end{proposition}
\begin{proof} One can verify the EMDA equations in the open regions where $f\equiv0$ as in \cite{HLLZ}. We omit the details.
\end{proof}

\subsection{Asymptotics at infinity and preservation of the bifurcate horizons}
\label{sec:harrison-end-asymptotics}

We first work in the original stationary coordinates $(t,x)$ of
\eqref{eq:af}, with $\T=\partial_t$ and $r=|x|$. By \eqref{eq:fields},
\begin{equation}\label{eq:lambda-components}
\begin{aligned}
 (\g_\lambda)_{00}&=-\frac{f}{s_\lambda},\\
 (\g_\lambda)_{0i}&=\frac{\g_{0i}}{s_\lambda},\\
 (\g_\lambda)_{ij}&=s_\lambda\g_{ij}
 -\frac{\lambda^2(1+s_\lambda)}{s_\lambda}\g_{0i}\g_{0j}.
\end{aligned}
\end{equation}
Since $\g_{0i}=O_6(r^{-2})$, the twist equation gives
$\D\psi=2\iota_\T({}^{\star_{\g}}F)={}^{\star_{\mathbf g}}
(\mathbf T^\flat\wedge d\mathbf T^\flat)
=O_5(r^{-3})$. Thus by \eqref{eq:seed},
\begin{equation}\label{eq:seed-decay}
 f=1-\frac{2M}{r}+O_6(r^{-2}),\quad \psi=O_6(r^{-2}).
\end{equation}
Here $M>0$. With the implicit constants being uniform in $0\le\lambda\le1$, we have
\begin{equation}\label{eq:uniform-end}
\begin{aligned}
 s_\lambda=1-\lambda^2+\frac{2\lambda^2M}{r}+O_6(r^{-2})
 \asymp 1-\lambda^2+r^{-1},\quad \frac{\psi}{s_\lambda}&=O_6(r^{-1}).
\end{aligned}
\end{equation}
The lower bound for $s_\lambda$  follows from $s_\lambda\ge 1-f$ and $s_\lambda\ge 1-\lambda^2$ since $0<f<1$ near infinity, which yields $s_\lambda\gtrsim 1-\lambda^2+(1-f)$.
In particular, $s_\lambda\gtrsim r^{-1}$ and $s_\lambda^{-2}\g_{0i}\g_{0j}=O_6(r^{-2})$.
Thus \eqref{eq:lambda-components} gives, uniformly for $0\le\lambda\le1$,
\begin{equation}\label{eq:lambda-end}
\begin{aligned}
 (\g_\lambda)_{00}
 &=-\left(1-\lambda^2+\frac{2M}{r}\right)^{-1}
   +O_6\big((1-\lambda^2+r^{-1})^{-2}r^{-2}\big),\\
 (\g_\lambda)_{0i}
 &=O_6\big((1-\lambda^2+r^{-1})^{-1}r^{-2}\big),\\
 (\g_\lambda)_{ij}
 &=\left(1-\lambda^2+\frac{2\lambda^2 M}{r}\right)\delta_{ij}
   +O_6\big((1-\lambda^2+r^{-1})r^{-1}\big).
\end{aligned}
\end{equation}

For fixed $\lambda<1$, we normalize the coordinates as in~\cite{HLLZ} by setting
$$
 t_\lambda=\frac{t}{\sqrt{1-\lambda^2}},\quad
 x_\lambda=\sqrt{1-\lambda^2}\,x,\quad r_\lambda=|x_\lambda|.
$$
In these coordinates, \eqref{eq:lambda-end} gives (with implicit constants depending on $\lambda$)
$$
\begin{aligned}
 (\g_\lambda)_{t_\lambda t_\lambda}
 &=-1+\frac{2M}{\sqrt{1-\lambda^2}\,r_\lambda}+O_6(r_\lambda^{-2}),\\
 (\g_\lambda)_{t_\lambda x_\lambda^i}
 &=O_6(r_\lambda^{-2}),\quad
 (\g_\lambda)_{x_\lambda^i x_\lambda^j}
 =\delta_{ij}+O_6(r_\lambda^{-1}).
\end{aligned}
$$
Thus $\g_\lambda$ is asymptotically flat for each $\lambda<1$.
These estimates are uniform on compact subintervals of $[0,1)$.
As $\lambda\uparrow1$, the region $r_\lambda\ge R$ recedes to infinity
in the original coordinates.

At $\lambda=1$, we have $s_1=\frac{2M}{r}+O_6(r^{-2})$, so
$$
 (\g_1)_{00}=-\frac r{2M}+O_6(1),\quad
 (\g_1)_{0i}=O_6(r^{-1}),\quad
 (\g_1)_{ij}=\frac{2M}{r}\delta_{ij}+O_6(r^{-2}).
$$
The constant $t$ slices are asymptotically conical and the metric induced by $s_1^{-1}\g_1$ on
these slices is asymptotically flat.

We next check that the transformation preserves each bifurcate horizon,
as in~\cite{Radu2026b,HLLZ}. Near a bifurcate sphere $S_i$, let
$\mathbf K$ be the local horizon generator vanishing on $S_i$ and
commuting with $\T$~\cite{AIKLocal}. Then $\mathbf K$ preserves
$\T^\flat$ and $f$, hence also $\g_\lambda$. Since $\T$ is tangent
to both horizons, $\g(\T,\mathbf K)=0$ on either of them.
On each horizon, \eqref{eq:fields} therefore gives
$$
\begin{aligned}
 \g_\lambda(\mathbf K,\cdot)&=s_\lambda\g(\mathbf K,\cdot),\\
 \D\big(\g_\lambda(\mathbf K,\mathbf K)\big)
 &=s_\lambda\D\big(\g(\mathbf K,\mathbf K)\big)
 =-2\kappa_i\g_\lambda(\mathbf K,\cdot),
\end{aligned}
$$
where $\kappa_i$ is the surface gravity of $\mathbf K$ in $\g$.
Thus both horizons remain Killing horizons of $\mathbf K$ with the
same surface gravity. This also applies when $\T$ vanishes identically
on $S_i$, in which case we may take $\mathbf K=\T$.

\subsection{The transformation of Kerr}\label{sec:kerr-example}

We illustrate the transformation at $\lambda=1$ on the Kerr exterior
with $|a|<M$. In the Boyer--Lindquist coordinates, write
$$
 \rho^2=r^2+a^2\cos^2\vartheta,\quad
 \Delta=r^2-2Mr+a^2,\quad \T=\partial_t .
$$
Separating the term containing $2Mr$ in the Kerr metric gives
$$
\begin{aligned}
 \g={}-\D t^2+\frac{2Mr}{\rho^2}
             (\D t-a\sin^2\vartheta\,\D\varphi)^2+\frac{\rho^2}{\Delta}\D r^2+\rho^2\D\vartheta^2
    +(r^2+a^2)\sin^2\vartheta\,\D\varphi^2 .
\end{aligned}
$$
Thus, with $s=s_1=1-f$, we read off
$$
 s=\frac{2Mr}{\rho^2},\quad
 \T^\flat=-\D t+s(\D t-a\sin^2\vartheta\,\D\varphi).
$$
The Ernst potential satisfies $1-\sigma=\frac{2M}{r+\ii a\cos\vartheta}$.

By \eqref{eq:fields}, $\g_1=s\g-(1+s)s^{-1}(\T^\flat)^2$.
In particular, the angular coefficient simplifies to
$$
 (\g_1)_{\varphi\varphi}
 =s\sin^2\vartheta\big(r^2+a^2+sa^2\sin^2\vartheta
                  -(1+s)a^2\sin^2\vartheta\big)
 =2Mr\sin^2\vartheta,
$$
and
$$
 \g_1=2Mr\left[
 -\frac{\Delta}{(2Mr)^2}\D t^2+\frac{\D r^2}{\Delta}
 +\D\vartheta^2+\sin^2\vartheta
 \left(\D\varphi-\frac{a}{2Mr}\D t\right)^2\right].
$$
The induced metric
$h_1$ on $t=0$ is spherically symmetric while the spacetime metric $\mathbf g_1$ remains only axisymmetric when $a\ne0$. For comparison, the Harrison transformation in \cite{Radu2026b,HLLZ} maps the Kerr spacetime to the Bertotti–Robinson spacetime at $q=0$, which is spacetime spherically symmetric. Writing
$\D\Omega^2=\D\vartheta^2+\sin^2\vartheta\,\D\varphi^2$, we obtain
$$
 h_1=2Mr\left(\frac{\D r^2}{\Delta}+\D\Omega^2\right),\quad
 h=s^{-1}h_1=\rho^2\left(\frac{\D r^2}{\Delta}+\D\Omega^2\right).
$$
Moreover, $h_1$ is still maximal in $\mathbf g_1$, as the $t=0$ slice in Kerr. The lapse $N_1$ and shift $Y_1$ of $h_1$ in $\mathbf g_1$ are
\begin{equation}\label{eq:kerr-lapse-shift}
 N_1=\sqrt{\frac{\Delta}{2Mr}},\quad Y_1=-\frac{a}{2Mr}\partial_\varphi.
\end{equation}

For later use, we decompose $\F_1$ into its electric and magnetic parts.
By \eqref{eq:regular-maxwell},
$$
\begin{aligned}
 \F_1
 &=\D\big(s^{-1}\T^\flat\big)
 =\D t\wedge\D\left(\frac{\rho^2}{2Mr}\right)
 -2a\sin\vartheta\cos\vartheta\,\D\vartheta\wedge\D\varphi\\
 &=\frac{r^2-a^2\cos^2\vartheta}{2Mr^2}\,\D t\wedge\D r
 -\frac{a^2\sin\vartheta\cos\vartheta}{Mr}\,\D t\wedge\D\vartheta
 -2a\sin\vartheta\cos\vartheta\,\D\vartheta\wedge\D\varphi .
\end{aligned}
$$
Consider the oriented orthonormal coframe for $\g_1$ given by
$$
\begin{aligned}
 e^0&=\frac{\sqrt\Delta}{\sqrt{2Mr}}\,\D t, &
 e^1&=\frac{\sqrt{2Mr}}{\sqrt\Delta}\,\D r,\\
 e^2&=\sqrt{2Mr}\,\D\vartheta, &
 e^3&=\sqrt{2Mr}\sin\vartheta
       \left(\D\varphi-\frac{a}{2Mr}\D t\right).
\end{aligned}
$$
Since $ {}^{\star_{\g_1}}(e^0\wedge e^1)=-e^2\wedge e^3$ and
$ {}^{\star_{\g_1}}(e^2\wedge e^3)=e^0\wedge e^1$, we obtain
$$
\begin{aligned}
 \F_1&=\frac{r^2-a^2\cos^2\vartheta}{2Mr^2}\,e^0\wedge e^1
       -\frac{a\cos\vartheta}{Mr}\,e^2\wedge e^3,\\
 {}^{\star_{\g_1}}\F_1&=-\frac{a\cos\vartheta}{Mr}\,e^0\wedge e^1
       -\frac{r^2-a^2\cos^2\vartheta}{2Mr^2}\,e^2\wedge e^3 .
\end{aligned}
$$
The dual vector $e_0$ is the future unit normal to $t=0$ in $\g_1$.
The corresponding unit normal in $s^{-1}\g_1$ is $n=\sqrt s\,e_0$.
Contracting both two-forms with $n$ and using
$\frac{\psi}{s}=\frac{a\cos\vartheta}{r}$, we obtain
\begin{equation}\label{eq:kerr-em}
\begin{aligned}
 E=\iota_n\F_1
   &=\frac{r^2-a^2\cos^2\vartheta}{r\rho\sqrt\Delta}\,\D r,\\
 B=\iota_n({}^{\star_{\g_1}}\F_1)
   &=-\frac{2a\cos\vartheta}{\rho\sqrt\Delta}\,\D r,\\
 E-\frac{\psi}{s}B&=\frac{\rho}{r\sqrt\Delta}\,\D r .
\end{aligned}
\end{equation}
We single out the last combination since the Maxwell equations in
\eqref{eq:emda} imply that $sE-\psi B$ is divergence-free.

Finally, the asymptotically flat metric $h$ is conformal to a spatial
Schwarzschild metric. Indeed, set
$$
 R=r-M+\sqrt{M^2-a^2}.
$$
Then $\Delta=R(R-2\sqrt{M^2-a^2})$ and the bifurcate sphere is given
by $R=2\sqrt{M^2-a^2}$.
Consequently,
\begin{equation}\label{eq:kerr-spatial-schwarzschild}
 \frac{R^2}{\rho^2}h
 =\frac{\D R^2}{1-\frac{2\sqrt{M^2-a^2}}{R}}+R^2\D\Omega^2 .
\end{equation}

\section{Connectedness of the bifurcate surface}\label{sec:connectedness}

Our starting point is the argument of Bunting--Masood-ul-Alam~\cite{BuntingMasoodulAlam1987}. On a static
vacuum slice orthogonal to $\T$, the lapse $N$ is harmonic in $h$,
vanishes on $S$ and satisfies $N=1-\frac{M}{r}+O(r^{-2})$.
Since $m_{\rm ADM}(h)=M$, the conformal change
$$
 h\mapsto\left(\frac{1+N}{2}\right)^4h
$$
produces a scalar-flat metric of zero ADM mass.

In this paper, the Bunting--Masood-ul-Alam argument is now carried out in the limit spacetime at $\lambda=1$.  We first seek a complete spacelike slice with boundary $S$.
In the spirit of Schoen--Yau's use of Jang's equation~\cite{SY81}, we prescribe the mean curvature of the slice to obtain the scalar curvature inequalities needed for the mass-capacity argument below.
Because $\mathbf g_1$ is asymptotically conical, we will make a simple conformal transformation to obtain an asymptotically flat spatial slice $h$. We then
seek $w>0$ tending to one at infinity such that $\bar h=w^4h$ is
scalar-flat and $S$ is minimal in $\bar h$. In place of the static
lapse we use the capacitary potential $V$ of $S$ in $(\Sigma,\bar h)$, whose existence is standard,
$$
 \Delta_{\bar h}V=0,\quad V|_S=0,\quad V\to1\quad\text{at infinity}.
$$
We define the capacity $\mathcal C$ of $S$ in $(\Sigma,\bar h)$ by the expansion
\begin{equation}\label{eq:jacobi-potential}
 V=1-\frac{\mathcal C}{r}+O_2\bigl(r^{-\frac{3}{2}}\bigr).
\end{equation}
The corresponding scalar-flat metric
$$
 \widetilde h=\left(\frac{1+V}{2}\right)^4\bar h
 =\left(\frac{w+wV}{2}\right)^4h
$$
has ADM mass
$$
 m_{\rm ADM}(\widetilde h)
 =m_{\rm ADM}(\bar h)-\mathcal C.
$$
Bray's mass-capacity inequality~\cite{Bray2001} gives
$m_{\rm ADM}(\bar h)\ge\mathcal C$, that is, $m_{\rm ADM}(\widetilde h)\ge0$ and his
rigidity statement implies that  $\bar h$ is isometric to a spatial Schwarzschild exterior and in particular $S$ is connected in the equality case. We mention that 
Miao~\cite{Miao2005} used Bray's mass-capacity inequality to reprove and generalize the static black hole uniqueness theorem of Bunting--Masood-ul-Alam~\cite{BuntingMasoodulAlam1987}.
Once the reverse inequality is established, the proof of Theorem \ref{thm:main}  is then completed.

\begin{remark}
In view of the analysis in Section~\ref{sec:kerr-example}, it is also
possible to recover the Kerr geometry directly by analyzing the equality
conditions in the mass-capacity argument and applying the inverse Harrison
transformation. For our purposes, it suffices to establish the connectedness
of $S$ and then, in the rotating case, appeal to the uniqueness
theorem of~\cite{HLLZ}. In the nonrotating case, the staticity theorem of
Sudarsky--Wald~\cite{SW93} and the uniqueness theorem of
Bunting--Masood-ul-Alam~\cite{BuntingMasoodulAlam1987} give the Schwarzschild exterior.
\end{remark}

For $a\ne0$, Bray's inequality is strict on the original
Boyer--Lindquist slice of Kerr since it is not a spatial Schwarzschild
exterior, whereas after the Harrison transformation the choice
$w^2=\frac{R}{\rho}$ gives precisely the Schwarzschild metric
by \eqref{eq:kerr-spatial-schwarzschild}.
As in~\cite{HLLZ}, the Harrison transformation is introduced to encode
the angular momentum of Kerr in the electromagnetic field, allowing
the spatial geometry to realize the spherically symmetric equality case.

\subsection{The prescribed mean curvature equation}
For a spacelike hypersurface in $\g_\lambda$ with induced metric
$h_\lambda$ and future unit normal $n_\lambda$, we use the conventions
$$
 K_\lambda(U,V)=\g_\lambda(\nabla_U n_\lambda,V),\quad
 H_\lambda=\tr_{h_\lambda}K_\lambda=\operatorname{div}_{\g_\lambda}n_\lambda.
$$
In~\cite{HLLZ} we constructed maximal slices for $q>0$ to establish
global hyperbolicity. The resulting
estimates allow us to include the critical parameter $\lambda=1$.

\begin{proposition}\label{prop:pmc}
For each $0\le\lambda\le1$ there exists a smooth spacelike hypersurface
$\Sigma_\lambda$ in $\g_\lambda$ with boundary $S$ satisfying
\begin{equation}\label{eq:pmc}
 \tr_{h_\lambda}K_\lambda=-n_\lambda\log\frac{|1-\lambda^2\sigma|}{\sqrt{1-\lambda^2 f}} .
\end{equation}
Its interior is a stationary graph $t=u_\lambda(x)$ over $\Sigma_0^\circ$.
The lapse $N_\lambda=-\g_\lambda(n_\lambda,\T)$ satisfies
$$
 0<L_\lambda:=\frac{|1-\lambda^2\sigma|}{\sqrt{1-\lambda^2 f}}N_\lambda\le1
 \quad\text{in the interior},\quad L_\lambda|_S=0.
$$
At $\lambda=1$, set $s=1-f$ and $h=s^{-1}h_1$. In the original coordinates $(t,x)$, we have
$$
\begin{aligned}
 \g_1(\T,\cdot)|_{\Sigma_1}&=O_3(r^{-\frac34}),\\
 \sqrt s\,N_1&=1-\frac Mr+O_3(r^{-\frac32}),\\
 h&=h_0+O_3(r^{-\frac32}),\\
 R(h)&=O_1(r^{-\frac72}).
\end{aligned}
$$
In particular, $m_{\rm ADM}(h)=M$. Moreover, $S$ is totally geodesic in $h$
and $\partial_\nu s=0$ on $S$, where $\nu$ is the outward unit normal to $S$
with respect to $h$.
\end{proposition}

\begin{proof}
The construction basically follows the line of the continuity argument of~\cite{HLLZ}, starting
from the maximal slice $\Sigma_0$. The main differences are, for openness, we must show that the
linearization of the prescribed mean curvature equation is invertible
for each fixed $\lambda<1$; for closedness, we establish estimates at
infinity in the original coordinates $(t,x)$ that are uniform up to
$\lambda=1$.

Write $\omega_\lambda=\frac{|1-\lambda^2\sigma|}{\sqrt{1-\lambda^2 f}}$
and suppress the subscript $\lambda$.
At a solution of \eqref{eq:pmc},
the normal linearization of $\omega(H+n\log\omega)$ in the direction
$bn$ is
$$
 \mathcal J(\omega b)
 =\bigl(\Delta_h-\D\log\omega\cdot\D-\mathcal V\bigr)(\omega b),
$$
where
$$
 \mathcal V=|K|^2+\Ric(\g)(n,n)+\Box_{\g}\log\omega-(n\log\omega)^2.
$$
To show openness, the key difference from \cite{HLLZ} is the non-negativity of the potential $\mathcal V$, which ensures the injectivity of the linearized equation by the maximum principle. The Fredholm argument  then gives invertibility of the linearized operator, and openness follows from the implicit function theorem. To see the non-negativity, we use the S-duality of the EMDA
equations~\cite{GS97}. In our conventions, the inversion
$$
 \E^{-2\widehat\phi}+\ii\widehat\kappa
 =\frac{1}{\E^{-2\phi}+\ii\kappa}
 =\frac{1}{1-\lambda^2\sigma},\quad
 \widehat{\F}=\E^{-2\phi}\,{}^{\star_{\g}}\F-\kappa\F
$$
preserves \eqref{eq:emda} with $\g$ unchanged. In particular,
$\widehat\phi=\log\omega$. Adding the dilaton equation for
$\widehat\phi$ to the $nn$ component of the Einstein equation, we see
that the terms involving $(n\widehat\kappa)^2$ and
$\widehat{\F}_{\mu\nu}\widehat{\F}^{\mu\nu}$ cancel. Hence
$$
\begin{aligned}
 \mathcal V
 &=|K|^2+\Ric(\g)(n,n)+\Box_{\g}\widehat\phi-(n\widehat\phi)^2\\
 &=|K|^2+(n\widehat\phi)^2
 +\frac12\E^{4\widehat\phi}|\D_\Sigma\widehat\kappa|_h^2
 +\E^{-2\widehat\phi}|\iota_n\widehat{\F}|_h^2\ge0.
\end{aligned}
$$

Since the stationary flow preserves \eqref{eq:pmc} and has decomposition $\mathbf T=N_\lambda n_\lambda+Y_\lambda$.
Hence the linearization $\mathcal J_\lambda L_\lambda=\mathcal J_\lambda(\omega_\lambda N_\lambda)=0$. Since $\T$ is tangent to $S$,
$L_\lambda|_S=0$. For each fixed $\lambda<1$, we have at infinity
$$
 N_\lambda\to\frac{1}{\sqrt{1-\lambda^2}},\quad
 \omega_\lambda\to\sqrt{1-\lambda^2},\quad
 L_\lambda=\omega_\lambda N_\lambda\to1.
$$
Applying the strong maximum principle and the Hopf lemma to $L_\lambda$, we obtain
$$
 0<L_\lambda\le1\quad\text{in the interior},\quad
 \partial_{\nu_\lambda}L_\lambda<0\quad\text{on }S,
$$
where $\nu_\lambda$ is the outward unit normal to $S$ in $\Sigma_\lambda$.

For closedness, the key difference from~\cite{HLLZ} is that this bound
$L_\lambda\le1$ from above yields uniform estimates in the original coordinates
$(t,x)$ even as $\lambda\uparrow1$. The remainder estimates at infinity are similar. Let $t=u(x)$ be a solution
with $\lambda<1$ and $u\to0$ at infinity. Writing $u_i=\partial_i u$, we have
$$
 L_\lambda=\omega_\lambda N_\lambda
 =\frac{\omega_\lambda}
 {\sqrt{-\g_\lambda^{00}+2\g_\lambda^{0i}u_i-\g_\lambda^{ij}u_i u_j}}.
$$
By the lapse bound $L_\lambda\le1$, we have
$$
 -\g_\lambda^{00}+2\g_\lambda^{0i}u_i-\g_\lambda^{ij}u_i u_j
 \ge\omega_\lambda^2.
$$
Using \eqref{eq:af}, \eqref{eq:fields}
and \eqref{eq:uniform-end}, we obtain the uniform estimate
$$
 |\D u|\le C(1-\lambda^2 f)r^{-\frac12}.
$$
Since $\T$ is timelike near infinity, we also have
$N_\lambda\ge\sqrt{-\g_\lambda(\T,\T)}=\sqrt{\frac{f}{1-\lambda^2 f}}$
and hence $L_\lambda\ge\sqrt f$, which is uniform even when $\lambda\uparrow 1$. 
By \eqref{eq:fields}, the prescribed mean curvature equation \eqref{eq:pmc} reads
$$
 \partial_i\left(\sqrt{-\det\g}\,L_\lambda
       (\g^{ij}u_j-\g^{i0})\right)=0.
$$
In particular, it is uniformly elliptic near infinity.
The estimates at infinity in~\cite{HLLZ} now give
$u_\lambda=O_4(r^{-\frac34})$ uniformly in $\lambda$.
The remaining compactness arguments of~\cite{HLLZ} apply up to $\lambda=1$.
In particular, $L_1\le1$ follows by taking the limit.

\begin{remark}
The prescribed mean curvature equation \eqref{eq:pmc} is the maximal
hypersurface equation in the conformally rescaled spacetime metric
$$
 \widehat{\g}_\lambda=\omega_\lambda^{\frac23}\g_\lambda.
$$
The mean curvature with respect to $\widehat{\g}_\lambda$ is
$$
 \widehat H_\lambda=\omega_\lambda^{-\frac13}
 \bigl(H_\lambda+n_\lambda\log\omega_\lambda\bigr).
$$
In compact regions including the bifurcate spheres, the estimates can be obtained by following the line of \cite{HLLZ} relative to $\widehat{\g}_\lambda$ because $\omega_\lambda$ have uniform positive lower bound. 
\end{remark}

We now set $\lambda=1$. On the graph $t=u_1(x)$, \eqref{eq:af},
\eqref{eq:fields} and \eqref{eq:uniform-end} give
$$
 \T^\flat|_{\Sigma_1}=\g_{0i}\,\D x^i-f\,\D u_1=O_3(r^{-\frac74}),
 \quad
 \g_1(\T,\cdot)|_{\Sigma_1}
 =\frac1s\T^\flat|_{\Sigma_1}=O_3(r^{-\frac34}).
$$
Since the pullback of $\g$ to the graph satisfies
$\g|_{\Sigma_1}=h_0+O_3(r^{-\frac72})$, from \eqref{eq:fields}, we have
$$
 h=\frac{h_1}{s}
 =\g|_{\Sigma_1}-\frac{1+s}{s^2}\bigl(\T^\flat|_{\Sigma_1}\bigr)^2
 =h_0+O_3(r^{-\frac32}).
$$
The lapse--shift decomposition and \eqref{eq:seed-decay} therefore imply
$$
 \sqrt s\,N_1
 =\sqrt{f+\left|\g_1(\T,\cdot)|_{\Sigma_1}\right|_h^2}
 =1-\frac Mr+O_3(r^{-\frac32}).
$$
The expansion of $h$ also gives
$m_{\rm ADM}(h)=m_{\rm ADM}(h_0)=M$. Since
$X_0^i=h_0^{ij}\g_{0j}=O_6(r^{-2})$ by \eqref{eq:af}, we have $2N_0K_0=-\mathcal L_{X_0}h_0=O_5(r^{-3})$ in view of stationarity. The vacuum constraint $R(h_0)=|K_0|_{h_0}^2$ then yields
$R(h)=R(h_0)+O_1(r^{-\frac72})=O_1(r^{-\frac72})$.

At last, each $S_i$ is the fixed point surface of a local Killing flow preserving
$s^{-1}\g_1$ and is thus totally geodesic in $s^{-1}\g_1$, hence in $h$.
The same boosts preserve $s$, so $\partial_\nu s=0$ on $S$.
\end{proof}

In what follows we use
only $\lambda=1$. Set $\Sigma=\Sigma_1$, $s=1-f$ and
$$
 h=s^{-1}h_1,\quad n=\sqrt s\,n_1,\quad K=s^{-\frac{1}{2}}K_1.
$$
Thus $n$ is the unit normal for $s^{-1}\g_1$, which induces $h$.
Here $K$ is the rescaled second fundamental form of $\Sigma$ in $\g_1$.
The second fundamental form in $s^{-1}\g_1$ is
$K-(n\log\sqrt s)h$. In this notation \eqref{eq:pmc} reads
\begin{equation}\label{eq:pmc-trace}
 \tr_h K=-n\log\frac{|1-\sigma|}{\sqrt s} .
\end{equation}

Note that 
$$\frac{s}{|1-\sigma|^2}=\mathrm{Re}\frac{(1-\bar\sigma)}{(1-\sigma)(1-\bar \sigma)}=\mathrm{Re}\frac{1}{1-\sigma}.$$
In Kerr (see Section \ref{sec:kerr-example}), $\mathrm{Re}\frac{1}{1-\sigma}=\frac{r}{2M}$. $n$ is a linear combination of $\partial_t$ and $\partial_\varphi$, so \eqref{eq:pmc-trace} reduces to maximal slice equation.

\subsection{Bray's mass-capacity inequality}\label{sec:forward}

In this section we seek a $w>0$ so that $\bar h=w^4 h$ is scalar-flat. 

\begin{lemma}\label{lem:scalar-flat-factor}
There exists a smooth positive function $w$ on $\Sigma$ satisfying
$$
\begin{cases} (-8\Delta_h+R(h))w=0,\\
 \partial_\nu w|_S=0,\\
 w\to1\quad\text{at infinity}.
 \end{cases}
$$
Moreover, $w=1-\frac{b}{r}+O_2\bigl(r^{-\frac32}\bigr)$ for some $b\in\mathbb R$,
and $\bar h=w^4h$ verifies
\begin{equation}\label{eq:mass-w}
 R(\bar h)=0,\quad H_{\bar h}|_S=0,\quad m_{\rm ADM}(\bar h)=M-2b.
\end{equation}
\end{lemma}

\begin{proof}
It suffices to show the coercivity 
$$\int_\Sigma (8|\D\varphi|_h^2+R(h)\varphi^2)\D V_h \ge c\int_{\Sigma} |\D\varphi|_h^2\D V_h$$
for compactly supported $\varphi$ with arbitrary trace on $S$ and some $c>0$. The other conclusions are then standard. To express $R(h)$, recalling that $h_1=sh$, we have
$$
sR(h_1)
=R(h)-2\Delta_h\log s
-\frac12|d\log s|_h^2.
$$
The scalar curvature $R(h_1)$ is related to the spacetime curvature via the constraint
\begin{equation}\label{eq:conformal-drift}
\begin{aligned}
sR(h_1)
 =sR(\g_1)+2\Ric(\g_1)(n,n)+|K|_h^2-(\tr_h K)^2.
\end{aligned}
\end{equation}
Since $s=\operatorname{Re}(1-\sigma)$, the prescribed mean curvature
equation \eqref{eq:pmc-trace} gives
$$
 \tr_h K=\frac1{2s}\operatorname{Re}\left(
 \frac{1-\overline\sigma}{1-\sigma}n\sigma\right)
 $$
 and therefore
 $$
 (\tr_h K)^2\le\frac{|n\sigma|^2}{4s^2}.
$$
By \eqref{eq:electric} and \eqref{eq:ric}, 
$$
sR(\g_1)+2\Ric(\g_1)(n,n)\ge \frac{|n\sigma|^2+|\D\sigma|_h^2}{2s^2}
$$
Combining with $|\D\sigma|_h^2\ge|\D s|_h^2$, we obtain
$$
 R(h)\ge 2\Delta_h\log s+\frac{1}{2} |\D\log s|_h^2+\frac{1}{2s^2}|\D s|_h^2=2\Delta_h\log s+ |\D\log s|_h^2 .
$$
Because $\partial_\nu s=\partial_\nu f=0$ on $S$, 
We have
\begin{equation}\label{eq:coercivity}
\begin{aligned}
 &\int_\Sigma\left(8|\D\varphi|_h^2+R(h)\varphi^2\right)\D V_h\\
 &\quad\ge\int_\Sigma\left(8|\D\varphi|_h^2
 -4\varphi\langle\D\varphi,\D\log s\rangle_h
 +\varphi^2|\D\log s|_h^2\right)\D V_h\\
 &\quad=\int_\Sigma\left(4|\D\varphi|_h^2+
 |2\D\varphi-\varphi\,\D\log s|_h^2\right)\D V_h .
\end{aligned}
\end{equation}
\end{proof}

Therefore, we achieve, by Bray's mass-capacity inequality \cite{Bray2001},
\begin{equation}\label{eq:lower-mass}
 m_{\rm ADM}(\bar h)\ge\mathcal C,
\end{equation}
 where $\mathcal C$ is the capacity of $S$ in $(\Sigma,\bar h)$, see \eqref{eq:jacobi-potential}.

\subsection{The reverse mass-capacity inequality}\label{sec:reverse}
In this section we are going to prove 
\begin{equation}\label{eq:reverse-capacity}
 m_{\rm ADM}(\bar h)\le\mathcal C.
\end{equation}
The proof of Theorem \ref{thm:main} is then completed.

The function $wV$ encodes the capacity of $S$ and satisfies the same
equation as $w$, with a homogeneous Dirichlet condition on $S$,
$$
\begin{cases} (-8\Delta_h+R(h))(wV)=w^5(-8\Delta_{\bar h}+R(\bar h))(V)=0,\\
  wV|_S=0,\\
 wV\to1\quad\text{at infinity}.
 \end{cases}
$$
In Bunting--Masood-ul-Alam's work \cite{BuntingMasoodulAlam1987}, they glue two conformal metrics 
$$
 h_\pm      =\left(\frac{1\pm N}{2}\right)^4h
$$
along $S$.  In the current case, we use two solutions $w$ (which is constant $1$ in static case) and $wV$ of the conformal Laplace equation.

To express the difference  $\mathcal C-m_{\rm ADM}(\bar h)$ in terms of a nonnegative term,  we compute
$$
 \operatorname{div}_h\big(w\D w+wV\D(wV)\big)
 =|\D w|_h^2+|\D(wV)|_h^2+\frac18 R(h)w^2(1+V^2).
$$
Since
$$
 w=1-\frac br+O_2\bigl(r^{-\frac32}\bigr),\quad
 wV=1-\frac{b+\mathcal C}{r}+O_2\bigl(r^{-\frac32}\bigr),
$$
the flux at infinity is $4\pi(2b+\mathcal C)$. To subtract $4\pi M$
from this flux, we seek a one-form $X$ satisfying
\begin{equation}\label{eq:reverse-bound}
 X(\nu)|_S=0,\quad X=-\frac{2M}{r^2}\,\D r+O(r^{-\frac52})\quad\text{at infinity}.
\end{equation}
Adding the divergence of $\frac14 w^2(1+V^2)X$ to both sides and we have (compare \eqref{eq:coercivity} with $X=-\D\log s$)
$$
\begin{aligned}
 &\operatorname{div}_h\left(w\D w+wV\D(wV)+\frac14w^2(1+V^2)X\right)\\
 &\quad=\left|\D w+\frac14 wX\right|_h^2
 +\left|\D(wV)+\frac14 wVX\right|_h^2\\
 &\quad\;+\frac14w^2(1+V^2)
 \left(\frac12 R(h)+\operatorname{div}_h X-\frac14|X|_h^2\right).
\end{aligned}
$$
If $X$ can be chosen such that $ R(h)+2\operatorname{div}_h X-\frac12|X|_h^2\ge0$, then the proof is done.  However, this cannot be true, since equality tells us that
$$\D w+\frac14 wX\equiv0,\quad\D(wV)+\frac14 wVX\equiv0,$$
which implies that $w\D V\equiv0$ and $V$ is a constant.  Therefore, we further write
$$
\begin{aligned}
 &\left|\D w+\frac14 wX\right|_h^2+
 \left|\D(wV)+\frac14 wVX\right|_h^2\\
 &\quad=(1+V^2)\left|\D w+\frac14 wX+\frac{wV}{1+V^2}\D V\right|_h^2
 +\frac{w^2}{1+V^2}|\D V|_h^2 .
\end{aligned}
$$
Integration by parts we have
\begin{equation}\label{eq:pair-energy}
\begin{aligned}
 &4\pi\big(\mathcal C-m_{\rm ADM}(\bar h)\big)
 =4\pi(2b+\mathcal C-M)\\
 &\quad=\int_\Sigma (1+V^2)
 \left|\D w+\frac14 wX+\frac{wV}{1+V^2}\D V\right|_h^2\,\D V_h\\
 &\quad\;+\frac14\int_\Sigma w^2(1+V^2)
 \left(\frac12 R(h)+\operatorname{div}_h X-\frac14|X|_h^2
 +\frac{4|\D V|_h^2}{(1+V^2)^2}\right)\D V_h .
\end{aligned}
\end{equation}
Thus it suffices to find $X$ satisfying \eqref{eq:reverse-bound} and 
\begin{equation}\label{eq:angular-bound}
 \frac12 R(h)+\operatorname{div}_h X-\frac14|X|_h^2
 +\frac{4|\D V|_h^2}{(1+V^2)^2}\ge0.
\end{equation}

It is instructive to see the equality in Kerr studied in Section~\ref{sec:kerr-example}.  The vanishing of the first square term in \eqref{eq:pair-energy}  gives
$$\D w+\frac14 wX+\frac{wV}{1+V^2}\D V=0$$
which implies that
$$X=-2\D\log\big(w^2(1+V^2)\big).$$
By \eqref{eq:kerr-spatial-schwarzschild},
$$
 w^2=\frac R\rho,\quad
 V=\sqrt{1-\frac{2\sqrt{M^2-a^2}}{R}}=\frac{\sqrt\Delta}{R}.
$$
Indeed, $w^4h$ is scalar-flat, $\partial_\nu w=0$ at $R=2\sqrt{M^2-a^2}$, and
$V$ is the capacitary potential of the Schwarzschild horizon.
Since $w^2(1+V^2)=\frac{2(r-M)}{\rho}$, we have$$
\begin{aligned}
 X=2\D\log\rho-2\D\log(r-M)=-\D\log s+\frac{\D r}{r}
     -\frac{4V}{1+V^2}\frac{\D r}{\sqrt\Delta}.
\end{aligned}
$$
Here we used $s=\frac{2Mr}{\rho^2}$. The next step is to express the two radial one-forms appearing in $X$ in terms of geometric quantities defined on a general stationary vacuum spacetime. Since our goal is to compute the divergence of $X$, it is convenient to express these two radial one-forms in terms of the electric and magnetic fields on the slice, which satisfy the Maxwell constraints.

\subsubsection{The electric and magnetic fields on the slice}\label{sec:drift-construction}
Unless otherwise indicated, we use $h$ for all spatial norms, inner products,
contractions, divergences and the Hodge star $\star$.
We orient $\Sigma$ by the future normal and identify tangent vectors
and one-forms via $h$. We also use the cross product
$$
 A\times B=\star(A\wedge B)=\iota_B(\star A).
$$

By \eqref{eq:harrison-metric}, $s^{-1}\g_1=A_1^*\g$ and $A_1(s\T)=\T$.
Thus $(s^{-1}\g_1)(s\T,s\T)=\g(\T,\T)=-f$. We decompose $s\T$
into its normal and tangential parts with respect to $s^{-1}\g_1$,
$$
 s\T=Nn+Y,\quad N=\sqrt s\,N_1,\quad s=1-N^2+|Y|^2,
$$
where $Y$ is tangent to $\Sigma$.
With respect to the unit normal $n$ for $s^{-1}\g_1$, the electric
and magnetic fields of $\F_1$ are
$$
 E=\iota_n\F_1,\quad B=\iota_n({}^{\star_{\g_1}}\F_1).
$$
Here we used conformal invariance of the spacetime Hodge star on two-forms.
Thus \eqref{eq:transformed-two-form} at $\lambda=1$ and the choice of orientation give
$$
 E+\ii B=\frac2s\iota_n A_1^*\mathcal F,\quad
 \F_1|_{T\Sigma}=\star B,\quad
 ({}^{\star_{\g_1}}\F_1)|_{T\Sigma}=-\star E.
$$

\begin{lemma}\label{lem:slice-fields}
The Ernst potential satisfies
\begin{equation}\label{eq:split-gradients}
\begin{aligned}
 s^{-1}n\sigma&=-Y\cdot(E+\ii B),\\
 s^{-1}\D_\Sigma\sigma&=N(E+\ii B)-\ii\,(E+\ii B)\times Y.
\end{aligned}
\end{equation}
The Maxwell constraints and the differential of $N$ along $\Sigma$ are given by
\begin{equation}\label{eq:field-divergences}
\begin{aligned}
 \operatorname{div}B&=0,\\
 \operatorname{div}(sE-\psi B)&=0,
\end{aligned}
\end{equation}
and the differential of the lapse $N$ verifies 
\begin{equation}\label{eq:slice-constraints}
 \D N-N\,\D\log\sqrt s=\frac12 E-K(Y,\cdot).
\end{equation}
\end{lemma}

\begin{proof}
Since $A_1(s\T)=\T$, the antisymmetry of $\mathcal F$ gives
$$
 (A_1^*\mathcal F)(s\T,U)
 =\mathcal F\left(\T,U-\frac{\T^\flat(U)}s\T\right)
 =\mathcal F(\T,U)
$$
for every spacetime vector $U$. Thus \eqref{eq:transformed-two-form}
and the definition of $\sigma$ give
$$
 \iota_{s\T}\big(\F_1+\ii\,{}^{\star_{\g_1}}\F_1\big)=\frac2s\iota_{\T}\mathcal F=\frac1s\D\sigma.
$$
With $s\T=Nn+Y$, the identities in \eqref{eq:split-gradients} now
follow from the standard electric-magnetic decomposition with respect to $n$.
By \eqref{eq:electric}, $\E^{-2\phi_1}=s$ and $\kappa_1=-\psi$. Since
$$
 \F_1|_{T\Sigma}=\star B,\quad
 \left(s\,{}^{\star_{\g_1}}\F_1+\psi\F_1\right)|_{T\Sigma}
 =-\star(sE-\psi B),
$$
the Maxwell equations \eqref{eq:emda} restricted to $\Sigma$ give
\eqref{eq:field-divergences}.

Taking $\lambda=1$ in \eqref{eq:regular-maxwell}, we have 
$\D(\g_1(\T,\cdot))=\F_1$. Since $s\T=Nn+Y$ and $\g_1(n,n)=-s$,
we have $N=-\g_1(\T,n)$. For $U$ tangent to $\Sigma$, the Killing
equation for $\T$ in $\g_1$ gives
$$
\begin{aligned}
 U(N)
 &=-\g_1(\nabla_U\T,n)-\g_1(\T,\nabla_U n)\\
 &=\frac12\F_1(n,U)-s^{-1}\g_1(Nn+Y,\nabla_U n)\\
 &=\frac12 E(U)+N\,U(\log\sqrt s)-K(U,Y).
\end{aligned}
$$
Here $\g_1(n,\nabla_U n)=-\frac12 U(s)$ and
$\g_1(Y,\nabla_U n)=\sqrt s\,K_1(U,Y)=sK(U,Y)$.
This proves \eqref{eq:slice-constraints}.
\end{proof}

\subsubsection{The construction of $X$}\label{sec:reciprocal}
Recall that on Kerr we have
$$
\begin{aligned}
 X=-\D\log s+\frac{\D r}{r}
     -\frac{4V}{1+V^2}\frac{\D r}{\sqrt\Delta}.
\end{aligned}
$$
We now express both radial one-forms as multiples of $sE-\psi B$,
which is divergence-free by \eqref{eq:field-divergences}.
By \eqref{eq:kerr-lapse-shift}, $N=\sqrt{s}N_1=\frac{\sqrt\Delta}{\rho}$ on Kerr.
Using this together with \eqref{eq:kerr-em} and $\frac{s}{|1-\sigma|}=\frac{r}{\rho}$, we obtain
$$
\begin{aligned}
 \frac{\D r}{r}&=\frac Ns(sE-\psi B),\\
 \frac{\D r}{\sqrt\Delta}&=\frac{1}{|1-\sigma|}(sE-\psi B).
\end{aligned}
$$
Thus on Kerr
$$
 X=-\D\log s+
 \left(\frac Ns-\frac{4V}{(1+V^2)|1-\sigma|}\right)(sE-\psi B).
$$

On a general stationary vacuum spacetime, the above choice may not be sufficient. We allow two corrections to
this expression, both of which vanish on Kerr. Substituting the second
radial identity into \eqref{eq:kerr-em} gives, on Kerr,
$$
 B=-\frac{2a\cos\vartheta}{\rho}\frac{\D r}{\sqrt\Delta}
   =-\frac{2\psi}{|1-\sigma|^2}(sE-\psi B).
$$
Thus the one-form
$$
 C=B+\frac{2\psi}{|1-\sigma|^2}(sE-\psi B)
$$
vanishes on Kerr. We try to find $X=-\D\log s+W$ in the form
$$
 W=\left(\frac Ns-\frac{4V}{(1+V^2)|1-\sigma|}\right)(sE-\psi B)
   +\alpha(sE-\psi B)+\beta C.
$$
For the first correction, we require that $\alpha$ vanish on Kerr.
The second correction vanishes on Kerr for any choice of $\beta$ since $C=0$ there. In our construction,  we  take
\begin{equation}\label{eq:beta}
\begin{aligned}
 \alpha&=-\frac{(\eta_N-\eta_V)_+}{2|1-\sigma|},\quad
 \beta=-\frac{N\psi}{s}+\frac{\eta\psi}{4|1-\sigma|},\\
 \eta&=\max\{\eta_V,\eta_N\},
\end{aligned}
\end{equation}
where
\begin{equation}\label{eq:eta-definitions}
 \eta_V=\frac{8V}{1+V^2},\quad
 \eta_N=\frac{N^2}{s+N^2}=\frac{N_1^2}{1+N_1^2}.
\end{equation}
Indeed, on Kerr, $R=r-M+\sqrt{M^2-a^2}\le r$, so
$$
 \eta_N=\frac{\Delta}{r^2+a^2}
 \le\frac{\Delta}{R^2}=V^2\le\eta_V.
$$
Hence $\alpha=0$ on Kerr. Substituting \eqref{eq:beta} into the expression for $W$, we obtain
\begin{equation}\label{eq:drift-family}
 W=\frac Ns(sE-\psi B-\psi C)
 -\frac{\eta}{2|1-\sigma|}\left(sE-\psi B-\frac12\psi C\right).
\end{equation}
The one-form $X=-\D\log s+W$ is locally Lipschitz. We first verify
\eqref{eq:reverse-bound} and then turn to \eqref{eq:angular-bound}.

\begin{proposition} $X=-\D\log s+W$ with $W$ defined by \eqref{eq:drift-family} satisfies \eqref{eq:reverse-bound}.
\end{proposition}

\begin{proof}
On $S$, we have $N=V=0$ and hence $\eta=0$. Both terms in
\eqref{eq:drift-family} vanish, so $X(\nu)=-\partial_\nu\log s=0$. Near infinity, viewing $Y$ as a one-form, we obtain from Proposition~\ref{prop:pmc}
$$
 Y=\g_1(\T,\cdot)|_\Sigma=\frac1s\T^\flat|_\Sigma=O_3(r^{-\frac34}),\quad
 N=\sqrt s\,N_1=1-\frac Mr+O_3(r^{-\frac32}).
$$
Since $\star B=\F_1|_{T\Sigma}=\D Y$ by \eqref{eq:regular-maxwell},
we have $B=O_2(r^{-\frac74})$. For the electric field, taking the real part of the tangential identity
in \eqref{eq:split-gradients} gives
$$
 -\D\log s=NE+B\times Y=NE+O(r^{-\frac52}).
$$
Since $s=\frac{2M}{r}+O_6(r^{-2})$ by \eqref{eq:uniform-end} and
$N=1+O(r^{-1})$, we obtain
$$
 E=-\frac1N\D\log s+O(r^{-\frac52})=\frac{\D r}{r}+O(r^{-2}).
$$
As $\frac{\psi}{s}=O(r^{-1})$, we have $C=O(r^{-\frac74})$.
Thus the two terms in \eqref{eq:drift-family} satisfy
$$
\begin{aligned}
 \frac Ns(sE-\psi B-\psi C)&=NE+O(r^{-\frac{11}4}),\\
 -\frac{\eta}{2|1-\sigma|}\left(sE-\psi B-\frac12\psi C\right)
 &=-\frac{\eta s}{2|1-\sigma|}E+O(r^{-\frac{11}4}).
\end{aligned}
$$
Near infinity $\eta=\eta_V$ since $\eta_N<1$ and $\eta_V\to4$. Hence
$$
 4-\eta=\frac{4(1-V)^2}{1+V^2}=O(r^{-2}),\quad
 \frac{s}{|1-\sigma|}=\left(1+\frac{\psi^2}{s^2}\right)^{-\frac12}
 =1+O(r^{-2}).
$$
It follows that $W=(N-2)E+O(r^{-\frac{11}4})$. Adding back $-\D\log s$, we obtain
\begin{equation}\label{eq:criterion-end}
 X=2(N-1)E+O(r^{-\frac52})=-\frac{2M}{r^2}\,\D r+O(r^{-\frac52}),
\end{equation}
as required in \eqref{eq:reverse-bound}.
\end{proof}

\begin{proposition} $X=-\D\log s+W$ with $W$ defined by \eqref{eq:drift-family} satisfies \eqref{eq:angular-bound}, that is,
\begin{equation*}
 \frac12 R(h)+\operatorname{div} X-\frac14|X|^2
 +\frac{4|\D V|^2}{(1+V^2)^2}\ge0.
\end{equation*}
\end{proposition}
\begin{proof}
Since $h_1=sh$, we have
$$
 \frac12 R(h)-\Delta\log s-\frac14|\D\log s|^2=\frac s2 R(h_1).
$$
Using $\operatorname{div}W+\frac12\D\log s\cdot W
=\frac1{\sqrt s}\operatorname{div}(\sqrt s\,W)$, we see that
\eqref{eq:angular-bound} is equivalent to
\begin{equation}\label{eq:weighted-curvature}
 \frac s2 R(h_1)+\frac1{\sqrt s}\operatorname{div}(\sqrt s\,W)
 -\frac14|W|^2+\frac{4|\D V|^2}{(1+V^2)^2}\ge0 .
\end{equation}
We consider the four terms in \eqref{eq:weighted-curvature} in turn.

\smallskip
\noindent\textbf{\boldmath 1. The term $\frac s2 R(h_1)$.} By \eqref{eq:conformal-drift}, we need to evaluate
$\frac12sR(\g_1)+\Ric(\g_1)(n,n)$ using \eqref{eq:ric}.
Since $\g_1(n,n)=-s$ and $h_1=sh$, raising spacetime indices with $\g_1$ gives
$$
 (\F_1)_{n\mu}(\F_1)_n{}^\mu=\frac1s|E|^2,\quad
 (\F_1)_{\mu\nu}(\F_1)^{\mu\nu}=\frac{2}{s^2}\bigl(|B|^2-|E|^2\bigr).
$$
The Maxwell term in \eqref{eq:ric} is trace-free, so it contributes
$$
 s\left(\frac1s|E|^2+\frac1{2s}\bigl(|B|^2-|E|^2\bigr)\right)
 =\frac12\bigl(|E|^2+|B|^2\bigr).
$$
The dilaton and axion terms in \eqref{eq:ric} are
$$
 2\D\phi_1\otimes\D\phi_1=\frac{\D s\otimes\D s}{2s^2},
 \quad
 \frac12\E^{4\phi_1}\D\kappa_1\otimes\D\kappa_1
 =\frac{\D\psi\otimes\D\psi}{2s^2}.
$$
Since $s\,\g_1^{-1}=h^{-1}-n\otimes n$ along $\Sigma$, their
respective contributions are
$$
 \frac{|\D_\Sigma s|^2+(ns)^2}{4s^2}
 \quad\text{and}\quad
 \frac{|\D_\Sigma\psi|^2+(n\psi)^2}{4s^2}.
$$
Adding the three contributions and using $\sigma=1-s+\ii\psi$, we obtain
$$
 \frac12sR(\g_1)+\Ric(\g_1)(n,n)
 =\frac12\bigl(|E|^2+|B|^2\bigr)+\frac{|n\sigma|^2+|\D_\Sigma\sigma|^2}{4s^2}.
$$
By \eqref{eq:split-gradients}, we have
$$
\begin{aligned}
 \frac{|n\sigma|^2}{s^2}
 &=(Y\cdot E)^2+(Y\cdot B)^2,\\
 \frac{|\D_\Sigma\sigma|^2}{s^2}
 &=|NE+B\times Y|^2+|NB-E\times Y|^2\\
 &=N^2\bigl(|E|^2+|B|^2\bigr)+|B\times Y|^2+|E\times Y|^2\\
 &\quad+4NY\cdot(E\times B).
\end{aligned}
$$
Here the two cross terms add since $E\cdot(B\times Y)=-B\cdot(E\times Y)=Y\cdot(E\times B)$. Using
$|E\times Y|^2=|Y|^2|E|^2-(Y\cdot E)^2$ and the same identity
for $B$, we obtain
$$
 \frac{|n\sigma|^2+|\D_\Sigma\sigma|^2}{4s^2}
 =\frac14\bigl(N^2+|Y|^2\bigr)\bigl(|E|^2+|B|^2\bigr)+NY\cdot(E\times B).
$$
Substituting into \eqref{eq:conformal-drift}, we obtain
\begin{equation}\label{eq:curvature-term}
\begin{aligned}
 \frac s2 R(h_1)
 &=\frac12\bigl(|K|^2-(\tr_h K)^2\bigr)
 +\frac14\bigl(2+N^2+|Y|^2\bigr)\bigl(|E|^2+|B|^2\bigr)\\
 &\quad+NY\cdot(E\times B).
\end{aligned}
\end{equation}

\smallskip
\noindent\textbf{\boldmath 2. The term $\frac1{\sqrt s}\operatorname{div}(\sqrt s\,W)$.} Both terms in \eqref{eq:drift-family} involve $\psi C$. By the Maxwell constraints \eqref{eq:field-divergences} and the
definition of $C$,
$$
\begin{aligned}
 \frac1s\operatorname{div}(\psi C)
 &=\frac{\D\psi}{s}\cdot B
 +\frac2s\D\left(\frac{\psi^2}{|1-\sigma|^2}\right)\cdot(sE-\psi B)\\
 &=\frac{\D\psi}{s}\cdot B
 +\frac{2(s\,\D\psi-\psi\,\D s)}{|1-\sigma|^2}\cdot(C-B).
\end{aligned}
$$
By \eqref{eq:split-gradients},
$$
\begin{aligned}
 \frac{\D\psi}s\cdot B
 &=N|B|^2-(E\times Y)\cdot B
  =N|B|^2+Y\cdot(E\times B),\\
 \frac{2(s\,\D\psi-\psi\,\D s)}{|1-\sigma|^2}
 &=N(B+C)-\frac{2s}{|1-\sigma|^2}\bigl((sE-\psi B)\times Y\bigr).
\end{aligned}
$$
Since $\bigl((sE-\psi B)\times Y\bigr)\cdot(C-B)=0$ by the definition of $C$, we obtain
$$
\begin{aligned}
 \frac1s\operatorname{div}(\psi C)
 &=N|B|^2+Y\cdot(E\times B)+N(B+C)\cdot(C-B)\\
 &=N|C|^2+Y\cdot(E\times B).
\end{aligned}
$$
By \eqref{eq:split-gradients}, the tangential and normal derivatives of the weight in \eqref{eq:pmc-trace} satisfy
\begin{equation}\label{eq:weight-derivatives}
\begin{aligned}
 -2\D\log\frac{|1-\sigma|}{\sqrt s}
 &=N\left(E-\frac{\psi}{s}(B+C)\right)+C\times Y,\\
 2n\log\frac{|1-\sigma|}{\sqrt s}
 &=Y\cdot\left(E-\frac{\psi}{s}(B+C)\right).
\end{aligned}
\end{equation}

\begin{subequations}\label{eq:weighted-divergence-term}
For the first term in \eqref{eq:drift-family}, we use $N=\sqrt s\,N_1$,
\eqref{eq:field-divergences}, \eqref{eq:slice-constraints} and the identity
for $\operatorname{div}(\psi C)$ above to obtain
\begin{equation}\label{eq:weighted-divergence-N}
\begin{aligned}
 &\frac1{\sqrt s}\operatorname{div}\bigl(N_1(sE-\psi B-\psi C)\bigr)\\
 &=\sqrt s\,\D N_1\cdot\left(E-\frac{\psi}{s}(B+C)\right)
   -\frac Ns\operatorname{div}(\psi C)\\
 &=\left(\frac12 E-K(Y,\cdot)\right)\cdot
    \left(E-\frac{\psi}{s}(B+C)\right)
    -N^2|C|^2-NY\cdot(E\times B).
\end{aligned}
\end{equation}
The last term cancels the contribution
$NY\cdot(E\times B)$ in \eqref{eq:curvature-term}. For the second term, using the fact that $C-B$ is proportional to $sE-\psi B$, we have
$$
\begin{aligned}
 (C\times Y)\cdot\left(sE-\psi B-\frac12\psi C\right)
 &=Y\cdot\bigl[(sE-\psi B)\times C\bigr]\\
 &=Y\cdot\bigl[(sE-\psi B)\times B\bigr]\\
 &=sY\cdot(E\times B).
\end{aligned}
$$
Thus the $sY\cdot(E\times B)$ term in $\operatorname{div}(\psi C)$
cancels the contribution of $C\times Y$ in the first line of
\eqref{eq:weight-derivatives}. We thus obtain
\begin{equation}\label{eq:weighted-divergence-eta}
\begin{aligned}
 &-\frac1{2\sqrt s}\operatorname{div}\left[
 \frac{\eta\sqrt s}{|1-\sigma|}\left(sE-\psi B-\frac12\psi C\right)\right]\\
 &=-\frac{\D\eta}{2|1-\sigma|}\cdot\left(sE-\psi B-\frac12\psi C\right)
 +\frac{\eta Ns}{4|1-\sigma|}|C|^2\\
 &\quad-\frac{\eta N}{4|1-\sigma|}\left(E-\frac{\psi}{s}(B+C)\right)
 \cdot\left(sE-\psi B-\frac12\psi C\right).
\end{aligned}
\end{equation}
\end{subequations}
The choice of $\beta$ in \eqref{eq:beta} is thus motivated by the cancellation
of all terms involving  $Y\cdot(E\times B)$.

\smallskip
\noindent\textbf{\boldmath 3. The term $-\frac14|W|^2$.} Expanding the square in \eqref{eq:drift-family}, we obtain
\begin{equation}\label{eq:quadratic-term}
\begin{aligned}
 -\frac14|W|^2
 &=-\frac{N^2}{4}\left|E-\frac{\psi}{s}(B+C)\right|^2
 -\frac{\eta^2}{16|1-\sigma|^2}\left|sE-\psi B-\frac12\psi C\right|^2\\
 &\quad+\frac{\eta N}{4|1-\sigma|}\left(E-\frac{\psi}{s}(B+C)\right)
 \cdot\left(sE-\psi B-\frac12\psi C\right).
\end{aligned}
\end{equation}

\smallskip
\noindent\textbf{\boldmath 4. The term $\frac{4|\D V|^2}{(1+V^2)^2}$.}
We will write
\begin{equation}\label{eq:V-square}
\begin{aligned}
 \frac{4|\D V|^2}{(1+V^2)^2}
 &=\left|\frac{2\D V}{1+V^2}
 -\frac{1-V^2}{1+V^2}\frac{sE-\psi B-\frac12\psi C}{|1-\sigma|}\right|^2\\
 &\quad-\frac{(1-V^2)^2}{(1+V^2)^2}
 \frac{\left|sE-\psi B-\frac12\psi C\right|^2}{|1-\sigma|^2}\\
 &\quad+\frac{4(1-V^2)}{(1+V^2)^2}\D V\cdot
 \frac{sE-\psi B-\frac12\psi C}{|1-\sigma|}.
\end{aligned}
\end{equation}

\smallskip
We now add \eqref{eq:curvature-term}, \eqref{eq:weighted-divergence-N},
\eqref{eq:weighted-divergence-eta}, \eqref{eq:quadratic-term} and \eqref{eq:V-square}.
The last terms in \eqref{eq:weighted-divergence-eta} and \eqref{eq:quadratic-term} cancel.
On $\{\eta_V\ge\eta_N\}$, we have $\eta=\eta_V$ and
$$
 \frac{\eta_V^2}{16}+\frac{(1-V^2)^2}{(1+V^2)^2}=1,\quad
 \frac12\D\eta_V=\frac{4(1-V^2)}{(1+V^2)^2}\D V.
$$
Thus the coefficients of the common square in \eqref{eq:quadratic-term} and \eqref{eq:V-square}
sum to $-1$, and the first term on the right of \eqref{eq:weighted-divergence-eta}
cancels the last term in \eqref{eq:V-square}. We discard the first square in \eqref{eq:V-square}.
On $\{\eta_V<\eta_N\}$, we discard the entire fourth term in \eqref{eq:weighted-curvature}.
Thus it remains to prove
\begin{equation}\label{eq:two-case-bound}
\begin{aligned}
 &\frac12\bigl(|K|^2-(\tr_h K)^2\bigr)
 -K(Y,\cdot)\cdot\left(E-\frac{\psi}{s}(B+C)\right)\\
 &\quad+\frac14(2+N^2+|Y|^2)(|E|^2+|B|^2)
 -\frac{N^2}{4}\left|E-\frac{\psi}{s}(B+C)\right|^2\\
 &\quad+\frac12 E\cdot\left(E-\frac{\psi}{s}(B+C)\right)
 +\left(\frac{\eta Ns}{4|1-\sigma|}-N^2\right)|C|^2\\
 &\ge
 \begin{cases}
 \displaystyle\frac{\left|sE-\psi B-\frac12\psi C\right|^2}{|1-\sigma|^2},
 &\eta_V\ge\eta_N,\\[1.2ex]
 \displaystyle\frac{\eta_N^2}{16}
 \frac{\left|sE-\psi B-\frac12\psi C\right|^2}{|1-\sigma|^2}
 +\frac{\D\eta_N\cdot\left(sE-\psi B-\frac12\psi C\right)}{2|1-\sigma|},
 &\eta_V<\eta_N.
 \end{cases}
\end{aligned}
\end{equation}

In the first line of \eqref{eq:two-case-bound} we complete the square in $K$.
Writing $\omega_1\odot\omega_2=\frac12(\omega_1\otimes\omega_2+\omega_2\otimes\omega_1)$, we obtain
$$
\begin{aligned}
 &\frac12\big(|K|^2-(\tr_h K)^2\big)
 -K(Y,\cdot)\cdot\left(E-\frac{\psi}{s}(B+C)\right)\\
 &=\frac12\left|K-(\tr_h K)h-Y\odot
       \left(E-\frac{\psi}{s}(B+C)\right)\right|^2\\
 &\quad-\frac{|Y|^2}{4}\left|E-\frac{\psi}{s}(B+C)\right|^2
 -\left(\tr_h K+\frac12 Y\cdot\left(E-\frac{\psi}{s}(B+C)\right)\right)^2.
\end{aligned}
$$
By the second line of \eqref{eq:weight-derivatives},
$$
 \frac12Y\cdot\left(E-\frac{\psi}{s}(B+C)\right)
 =n\log\frac{|1-\sigma|}{\sqrt s}.
$$
The prescribed mean curvature equation \eqref{eq:pmc-trace} cancels
the last square. Note that the term in the last square is simply the trace of the tensor in the first square.  \eqref{eq:pmc-trace}
is precisely the condition that the tensor in the first square be trace-free.

We combine $-\frac{|Y|^2}{4}\left|E-\frac{\psi}{s}(B+C)\right|^2$
with the last term in the second line of \eqref{eq:two-case-bound}.
To deal with this term, we note that
\begin{equation}\label{eq:field-difference}
 C-B=\frac{\psi}{s}\left(2E-\frac{\psi}{s}(B+C)\right).
\end{equation}
Taking the inner product of \eqref{eq:field-difference} with $B+C$, we have
\begin{equation}\label{eq:field-norm}
 |E|^2+|B|^2
 =\left|E-\frac{\psi}{s}(B+C)\right|^2+|C|^2.
\end{equation}
We also rewrite \eqref{eq:field-difference} as
\begin{equation}\label{eq:field-sum}
 2E-\frac{\psi}{s}(B+C)=\frac{2s}{|1-\sigma|^2}(sE-\psi B).
\end{equation}
Using \eqref{eq:field-norm} and $s=1-N^2+|Y|^2$, we collect the remaining
terms on the left of \eqref{eq:two-case-bound} that are independent of $\eta$.
\begin{align*}
 &\frac14\bigl(2+N^2+|Y|^2\bigr)\bigl(|E|^2+|B|^2\bigr)
 -\frac{N^2+|Y|^2}{4}\left|E-\frac{\psi}{s}(B+C)\right|^2\\*
 &\quad+\frac12 E\cdot\left(E-\frac{\psi}{s}(B+C)\right)-N^2|C|^2\\
 &=\frac{s+1-2N^2}{4}|C|^2
 +\frac12\left(2E-\frac{\psi}{s}(B+C)\right)
 \cdot\left(E-\frac{\psi}{s}(B+C)\right)\\
 &=\frac{s+1-2N^2}{4}|C|^2
 +\underbrace{\frac{sE-\psi B}{|1-\sigma|}\cdot\frac{sE-\psi B-\psi C}{|1-\sigma|}}_{\text{by \eqref{eq:field-sum}}}\\*
 &=\frac{s+1-2N^2}{4}|C|^2
 +\frac{\left|sE-\psi B-\frac12\psi C\right|^2}{|1-\sigma|^2}
 -\frac{\psi^2}{4|1-\sigma|^2}|C|^2\\*
 &=\frac14\left(s+\frac{s^2}{|1-\sigma|^2}-2N^2\right)|C|^2
 +\frac{\left|sE-\psi B-\frac12\psi C\right|^2}{|1-\sigma|^2}.
\end{align*}
Restoring the term $\frac{\eta Ns}{4|1-\sigma|}|C|^2$, we see that the
left-hand side of \eqref{eq:two-case-bound} equals
\begin{equation}\label{eq:drift}
\begin{aligned}
 &\frac12\left|K-(\tr_h K)h-Y\odot
       \left(E-\frac{\psi}{s}(B+C)\right)\right|^2\\
 &\quad+\frac14\left(s+\frac{s^2}{|1-\sigma|^2}-2N^2+
       \frac{\eta Ns}{|1-\sigma|}\right)|C|^2
 +\frac{\left|sE-\psi B-\frac12\psi C\right|^2}{|1-\sigma|^2}.
\end{aligned}
\end{equation}

We bound the coefficient of $|C|^2$ from below. The lapse bound in Proposition~\ref{prop:pmc} gives
$0\le L_1=\frac{|1-\sigma|N_1}{\sqrt s}=\frac{N|1-\sigma|}{s}\le1$,
so $0\le N\le\frac{s}{|1-\sigma|}$. Since $s+N^2=1+|Y|^2\ge1$, we have
\begin{equation}\label{eq:magnetic-bound}
\begin{aligned}
 s+\frac{s^2}{|1-\sigma|^2}-2N^2+\frac{\eta Ns}{|1-\sigma|}
 &\ge s+N^2-2N^2+\eta N^2\\
 &=s-(1-\eta)N^2\\
 &\ge s-\frac{sN^2}{s+N^2}=\frac{s^2}{s+N^2}\\
 &\ge\frac{s^2}{(s+N^2)^2}=(1-\eta_N)^2.
\end{aligned}
\end{equation}
The second inequality uses $\eta\ge\eta_N$.
The lower bound in \eqref{eq:magnetic-bound} will be used below to absorb the term involving $\D\eta_N$.

On $\{\eta_V\ge\eta_N\}$, the last term in \eqref{eq:drift} is exactly
the required lower bound in \eqref{eq:two-case-bound}, and the other two terms are nonnegative by
\eqref{eq:magnetic-bound}.

On $\{\eta_V<\eta_N\}$ we estimate $|\D\eta_N|$ directly. Differentiating the expression for $\eta_N$ in
\eqref{eq:eta-definitions} and using \eqref{eq:slice-constraints} and $s(1+N_1^2)=1+|Y|^2$, we obtain
\begin{equation}\label{eq:lapse-differential}
 \frac{\D\eta_N}{1-\eta_N}
 =\frac{2N_1}{1+N_1^2}\D N_1
 =\frac{N}{1+|Y|^2}\big(E-2K(Y,\cdot)\big).
\end{equation}
To estimate $|K(Y,\cdot)|$ in \eqref{eq:lapse-differential}, we use the first square in \eqref{eq:drift} and obtain
$$
\begin{aligned}
 |K(Y,\cdot)|
 &\le \left|\left(K-(\tr_h K)h-Y\odot\left(E-\frac{\psi}{s}(B+C)\right)\right)(Y,\cdot)\right|\\
 &\quad+|Y|\left|\tr_h K+\frac12Y\cdot\left(E-\frac{\psi}{s}(B+C)\right)\right|
 +\frac{|Y|^2}{2}\left|E-\frac{\psi}{s}(B+C)\right|\\
 &\le |Y|\left|K-(\tr_h K)h-Y\odot\left(E-\frac{\psi}{s}(B+C)\right)\right|
 +\frac{|Y|^2}{2}\left|E-\frac{\psi}{s}(B+C)\right|,
\end{aligned}
$$
where the middle term vanishes by the prescribed mean curvature equation \eqref{eq:pmc-trace}.
Since $N\le\frac{s}{|1-\sigma|}$, the norm identity \eqref{eq:field-norm} and the triangle
inequality give
$$
\begin{aligned}
 N\sqrt{|E|^2+|B|^2}
 &\le\frac{\sqrt{|sE-\psi B-\psi C|^2+s^2|C|^2}}{|1-\sigma|}\\
 &\le\frac{\left|sE-\psi B-\frac12\psi C\right|}{|1-\sigma|}
 +\frac{\sqrt{s^2+\frac14\psi^2}}{|1-\sigma|}|C|
 \le\frac{\left|sE-\psi B-\frac12\psi C\right|}{|1-\sigma|}+|C|.
\end{aligned}
$$
This bounds both $N|E|$ and $N\left|E-\frac{\psi}{s}(B+C)\right|$ in view of \eqref{eq:field-norm}.
Using $2|Y|\le1+|Y|^2$ and $N\le1$ in \eqref{eq:lapse-differential},
we obtain
$$
\begin{aligned}
 \frac{|\D\eta_N|}{1-\eta_N}
 &\le \frac{N|E|+N|Y|^2\left|E-\frac{\psi}{s}(B+C)\right|}{1+|Y|^2}\\
 &\quad+\frac{2N|Y|}{1+|Y|^2}
 \left|K-(\tr_h K)h-Y\odot\left(E-\frac{\psi}{s}(B+C)\right)\right|\\
 &\le \left|K-(\tr_h K)h-Y\odot\left(E-\frac{\psi}{s}(B+C)\right)\right|
 +|C|+\frac{\left|sE-\psi B-\frac12\psi C\right|}{|1-\sigma|}.
\end{aligned}
$$
Multiplying by $1-\eta_N$ and using $0<1-\eta_N\le1$ gives
$$
\begin{aligned}
 |\D\eta_N|&\le
 \left|K-(\tr_h K)h-Y\odot\left(E-\frac{\psi}{s}(B+C)\right)\right|\\
 &\quad+(1-\eta_N)|C|+\frac{\left|sE-\psi B-\frac12\psi C\right|}{|1-\sigma|}.
\end{aligned}
$$
We subtract the second expression on the right of \eqref{eq:two-case-bound}
from \eqref{eq:drift} and apply \eqref{eq:magnetic-bound}. Substituting the
above estimate for $|\D\eta_N|$ and completing the squares, we obtain
\begin{align*}
 &\frac12 R(h)+\operatorname{div}_h X-\frac14|X|^2\\*
 &\ge \frac12\left|K-(\tr_h K)h-Y\odot
       \left(E-\frac{\psi}{s}(B+C)\right)\right|^2
       +\frac14(1-\eta_N)^2|C|^2\\*
 &\quad+\left(1-\frac{\eta_N^2}{16}\right)
       \frac{\left|sE-\psi B-\frac12\psi C\right|^2}{|1-\sigma|^2}
       -\frac{|\D\eta_N|}{2}\frac{\left|sE-\psi B-\frac12\psi C\right|}{|1-\sigma|}\\
 &\ge \frac12\left(\left|K-(\tr_h K)h-Y\odot
       \left(E-\frac{\psi}{s}(B+C)\right)\right|
       -\frac{\left|sE-\psi B-\frac12\psi C\right|}{2|1-\sigma|}\right)^2\\*
 &\quad+\frac14\left((1-\eta_N)|C|
       -\frac{\left|sE-\psi B-\frac12\psi C\right|}{|1-\sigma|}\right)^2\\*
 &\quad+\frac{2-\eta_N^2}{16}
       \frac{\left|sE-\psi B-\frac12\psi C\right|^2}{|1-\sigma|^2}
 \ge 0.
\end{align*}
Thus \eqref{eq:angular-bound} holds in both cases. \end{proof}

Therefore we establish the reverse mass-capacity inequality and complete the proof of Theorem \ref{thm:main}.

\end{document}